\documentclass[11pt,a4paper]{article}
\usepackage[T1]{fontenc}
\usepackage{lmodern}
\usepackage{microtype}
\usepackage{multicol}
\usepackage[a4paper,left=25mm,right=25mm,top=24mm,bottom=26mm]{geometry}
\usepackage{amsmath,amssymb,amsthm,mathtools,booktabs,array,tikz}
\usetikzlibrary{arrows.meta,positioning,calc}
\usepackage{xurl}
\usepackage[hidelinks]{hyperref}
\usepackage{bookmark}
\hypersetup{
  pdftitle={Sparse Point-Line Incidence Systems: Realizability, Universality, and Nilpotence},
  pdfauthor={Bodhayan Roy},
  pdfsubject={Research preprint},
  pdfkeywords={point-line incidence, existential theory of the reals, scheme universality, nilpotence, polynomial identity testing}
}
\newtheorem{theorem}{Theorem}
\newtheorem{lemma}[theorem]{Lemma}
\newtheorem{proposition}[theorem]{Proposition}
\newtheorem{corollary}[theorem]{Corollary}
\theoremstyle{definition}

\newtheorem{example}[theorem]{Example}
\theoremstyle{remark}

\makeatletter
\renewcommand*\l@section{\@dottedtocline{1}{0em}{2.1em}}
\makeatother
\title{Sparse Point-Line Incidence Systems:\\ Realizability, Universality, and Nilpotence}
\author{Bodhayan Roy\\[3pt]
\small Indian Institute of Technology Kharagpur, India}
\date{5 December 2026}

\newcommand{\PP}{\mathbb P}
\newcommand{\QQ}{\mathbb Q}
\newcommand{\AffineSpace}{\mathbb A}
\newcommand{\GG}{\mathbb G_m}
\newcommand{\NN}{\mathcal N}
\newcommand{\PGL}{\operatorname{PGL}}
\newcommand{\Spec}{\operatorname{Spec}}
\newcommand{\Id}{\mathrm I}
\newcommand{\tr}{\operatorname{tr}}

\begin{document}
\maketitle
\begin{abstract}
We investigate the computational and algebraic expressive power of sparse planar point--line incidence systems. We give a linear-size transformation from signed collinearity to linear three-uniform, exactly five-regular incidence systems with three-vertex-connected Levi graphs, excluding the named eight-line Pappus antecedent and complete ten-line Desargues configuration. Over every infinite field, including characteristic two, the source is realizable if and only if the output has a strict representation, equivalently a weak-injective representation. Thus full-line recognition under these simultaneous restrictions is $\exists\mathbb R$-complete. Rationally witnessed universal proper-triple collinearity is $\mathrm{co}\text{-}\exists\mathbb R$-complete on the same class of antecedents. We realize arbitrary downward-closed validity spectra on Boolean lattices of number fields and give linear-size systems requiring exponential joint number-field degree. A canonical marked peeling and one-object decomposition yield fixed-parameter decision, forcing and weighted line-retention algorithms in the largest relevant block size.

Over $\mathbb Z[1/2]$, before exact-degree completion, the entire exact output realization scheme maps smoothly and surjectively onto the signed source, locally as an open of a product with affine space. Its fibres are geometrically integral and rational. The decoder preserves actual equations, algebraic component structure, and local singularities up to smooth equivalence. Combined with classical scheme universality this yields universality at maximum degree five; a separate smooth completion yields exact-degree-five universality on a specified open in characteristic zero.

In characteristic zero we establish a sharp degree threshold for higher nilpotence. Every connected exact subcubic realization scheme has square-zero nilradical and is a local complete intersection. Every possible nonreduced component is generically double with rational reduced support. Stress circulations and induced-cycle projective return equations give a polynomial-time reduction of cubic geometric reducedness to polynomial identity testing, placing it in BPP. At degree four we construct rational, three-connected, exactly four-regular full-matroid configurations with unbounded nilpotency index and generic multiplicity, and a 21-point example with embedded nilpotence. Hence four is also the sharp threshold for failure of universal Cohen--Macaulayness and the local complete-intersection property. Full subcubic reducedness and arbitrary degree-four scheme universality remain open.
\end{abstract}
\noindent\textbf{Keywords:} incidence realizability; existential theory of the reals; scheme universality; sparse configurations; nilpotence; polynomial identity testing.
\clearpage
\tableofcontents
\clearpage
\section{Introduction}\label{sec:intro}
Point--line incidence systems encode geometric constraints by specifying which labelled points belong to which labelled lines. A basic algorithmic question is whether such a specification has a realization in the plane. A second question is whether its incidence equations have a geometrically regular solution space. In general, both questions can be difficult: real rank-three matroid representability is $\exists\mathbb R$-complete~\cite{KimMesmayMiltzow}, and universality theorems allow arbitrary algebraic singularities in realization schemes~\cite{LeeVakil,Cartwright,MichelucciSchreck}. These general results do not determine how much expressive power survives if every prescribed line contains just three points and every point belongs to only a few prescribed lines.

We study these two questions together. Our sparsification theorem transforms an arbitrary signed-collinearity instance into a bounded-degree triple system, without changing feasibility. Its stronger algebraic version describes the entire output scheme locally over the input, by affine parameters and open exclusions. This makes it possible to distinguish the expressive power of incidence constraints from the complexity of the particular auxiliary drawing. At low degrees, a different mechanism applies: the incidence graph controls linearized motion and restricts the multiplicities that can occur in the actual scheme. Degree four already allows unbounded nilpotence, despite strong connectivity and regularity restrictions.

In geometric constraint solving, the incidence Jacobian detects first-order motions but does not distinguish genuine deformations from obstructed motions. For example, $t=0$ and $t^2=0$ define the same field-valued points, yet the latter permits the motion $t=\epsilon$ over the dual numbers, which cannot lift with that first-order term to $k[\epsilon]/(\epsilon^3)$. Retaining the equations rather than their radical is thus essential to the structural question. All parts of our programme use the same conventions for named incidences; our explicit degree-four upper constructions satisfy the stronger full-matroid condition excluding every unlisted collinear triple.

\paragraph{Realizability and universality.} A signed instance specifies collinearity or noncollinearity for indexed triples of distinct point labels. Strict representations of a named incidence system require exactly its prescribed point--line memberships; weak-injective representations retain both point and line injectivity but allow additional memberships. Precise definitions, including the literal named Pappus and Desargues patterns $P_8,D_{10}$, are given in Section~\ref{sec:model}.
\begin{theorem}[Exact-five realizability]\label{thm:hardness}
There is a linear-size, linear-time transformation from signed collinearity on $n\ge2$ labelled points to a linear three-uniform exactly five-regular named incidence system with three-vertex-connected Levi graph and no named copy of $P_8$ or $D_{10}$. For every infinite field, the signed instance is realizable if and only if the output is strictly realizable, if and only if it is weak-injectively realizable. In particular, over the reals both recognition problems for full lines under these simultaneous restrictions are $\exists\mathbb R$-complete.
\end{theorem}
\begin{theorem}[Entire-output sparse normal form]\label{thm:sparsify}
Over $A=\mathbb Z[1/2]$, let $S_C$ be the actual signed realization scheme of an instance $C$ on $n\ge2$ points. There is a linear-size exact named triple system $B(C)$ with degrees in $\{3,4,5\}$, three-connected Levi graph and no named $P_8,D_{10}$, and a canonical morphism $\pi_C:X_{B(C)}\to S_C$ defined on the entire exact output. There is a finite Zariski-open cover by $V\subset S_C$ on which
\[
\pi_C^{-1}(V)\simeq\Omega_V\subset V\times_A\AffineSpace_A^D,
\]
with $\Omega_V$ open and $D$ constant. This morphism is smooth and surjective, with geometrically integral rational residue-field fibres. It admits same-field lifts over every infinite field of characteristic different from two. If $q_+$ and $q_-$ count positive and negative clauses (including the negative scaffold), and $R=6(q_++q_-)+2n$, then $D=2+2q_-+6q_++14R$.
\end{theorem}
\begin{corollary}[Algebraic universality]\label{cor:universality}
Every affine scheme of finite type over $\mathbb Z[1/2]$ is the target of a smooth surjection from an entire exact named triple-line realization scheme satisfying the restrictions of Theorem~\ref{thm:sparsify}, with geometrically integral rational fibres. The corresponding conclusion holds over $\QQ$. Over characteristic zero, with exact degree five in place of maximum degree five, there is a smooth surjection with geometrically integral fibres from a specified open of the exact output. Consequently arbitrary finite-type scheme singularities over $\QQ$ occur up to smooth equivalence even under exact degree five, three-connectivity, and the two named-pattern exclusions.
\end{corollary}
For the entire-output map, algebraic irreducible components, connected components, component intersections and stable birational types are preserved, as is the local scheme structure up to smooth equivalence. The proofs separate feasibility padding from smooth padding: the nine-layer completion used for Theorem~\ref{thm:hardness} is not asserted to give a smooth decoder. Real Euclidean connectedness is also not preserved by the entire-output construction; we give an explicit exponential separation.

\paragraph{Universal forcing, field spectra and tractability.}
Theorem~\ref{thm:witnessed} gives a polynomial-time, rationally witnessed reduction from polynomial root nonexistence to universal collinearity, with exactly-five regular three-connected antecedents excluding $P_8,D_{10}$. Corollaries~\ref{cor:spectra} and~\ref{cor:fielddegree} give arbitrary downward-closed validity patterns and exponential minimum number-field degrees. The algorithmic complement to these hardness results is Theorem~\ref{thm:fpt}: canonical marked peeling and block decomposition give $2^{O(b\log(b+2))}\operatorname{poly}(N)$ decision and retention algorithms, with the analogous marked-core parameter for a queried triple. These decision algorithms are distinct from the geometric reducedness test below.

\paragraph{Structural thresholds.} Write $\NN_X$ for the nilradical sheaf of a scheme $X$ and $D_s=\QQ[e_1,\ldots,e_s]/(e_1^2,\ldots,e_s^2)$, an Artinian algebra of length $2^s$ with nilradical of index $s+1$.
\begin{theorem}[Subcubic bound]\label{thm:lower}
Over any characteristic-zero field $k$, every connected exact triple-line incidence scheme of maximum point degree at most three is locally a complete intersection and has $\NN_X^2=0$, also after extending the field. A noncubic connected component is smooth. Every nonreduced geometric component is generically double, and its unframed reduced support is defined over $k$ and $k$-rational. If such a component exists, it contains a $k$-rational point with completed unframed local ring $k[[s_1,\ldots,s_n,e]]/(e^2)$, where $n$ is the number of points of the cubic system.
\end{theorem}
\begin{theorem}[Reducedness algorithm]\label{thm:algorithm}
Given a connected cubic triple-line incidence system, geometric reducedness of its exact realization scheme over $\QQ$ admits a deterministic polynomial-time Turing reduction to arithmetic circuit polynomial identity testing (PIT). In particular, this decision problem is in BPP. The same holds when all unspecified point triples are forbidden; the empty scheme counts as reduced.
\end{theorem}
\begin{theorem}[Sharp upper bound]\label{thm:upper}
For every integer $m\geq 2$ there is a rationally realizable rank-three matroid on $45m$ points with $60m$ nontrivial lines, each a triple, exactly four triple lines through each point, and Levi vertex and edge connectivity three. A nonempty open of its projectively framed realization scheme is $V_m\times\Spec D_{3m}$, where $V_m$ is a nonempty open of $\AffineSpace^{30m-8}_{\QQ}$. In particular this open has generic multiplicity $2^{3m}$ and nilradical index $3m+1$.
\end{theorem}
\begin{theorem}[Embedded nilpotence]\label{thm:embedded}
There is a rationally realizable rank-three matroid with 21 points, 28 triple lines, exactly four triple lines through each point and Levi connectivity three, whose unframed completed local ring at a rational realization is
\[
\QQ[[z_1,\ldots,z_{15},\delta,r]]/(r^2,\delta r).
\]
It has smooth reduced support but an embedded associated prime and is not Cohen--Macaulay (hence not a local complete intersection).
\end{theorem}
Theorems~\ref{thm:lower} and~\ref{thm:upper} show that four is the minimum maximum point degree allowing $\NN_X^2\ne0$ in a connected exact triple-line scheme. At degree four no uniform bound on the nilpotency index is possible. This is a sharp threshold for \emph{higher} nilpotence, not for nonreducedness itself. Theorems~\ref{thm:lower} and~\ref{thm:embedded} also give a sharp threshold for failure of the universal local complete-intersection and Cohen--Macaulay properties. Connectedness in the nilpotence theorem matters: a disjoint union of $c$ cubic components has the weaker bound $\NN_X^{c+1}=0$. Since local complete intersections cannot represent arbitrary local singularity types up to smooth equivalence, Theorem~\ref{thm:lower} and Corollary~\ref{cor:universality} put the characteristic-zero scheme-universality threshold in $\{4,5\}$. This is a separate question from the hardness threshold for real realizability.

\paragraph{Related work.}
The universality of configuration spaces originates in work of Mn\"ev~\cite{Mnev1988}. Shor~\cite{Shor1991} established NP-hardness of pseudoline stretchability and gave a complexity-oriented account of Mn\"ev's reduction. Stretchability prescribes oriented combinatorial data, whereas our signed-collinearity source specifies only vanishing and nonvanishing determinants. Sturmfels~\cite{Sturmfels1987,Sturmfels1991} treated Diophantine encodings, coordinatizability and the computational algebra of projective configurations. These are foundational precedents for the arithmetic and realization-space questions here. The rank-three hardness theorem of Kim, de Mesmay and Miltzow~\cite{KimMesmayMiltzow} and the scheme-universality theorems of Lee--Vakil and Cartwright~\cite{LeeVakil,Cartwright} are inputs to our reductions. Our contribution is a linear-size transfer retaining expressive power under named incidence sparsity, not unrestricted rank-three universality. Michelucci and Schreck~\cite{MichelucciSchreckEarly,MichelucciSchreck} study forced incidences, algebraic universality and dependence detection. Richter-Gebert~\cite{RichterGebert1995} developed mechanical incidence theorem proving using bracket calculations. Our witnessed-forcing problem instead has an explicit exact antecedent and a supplied rational realization, and our reduction imposes simultaneous incidence-size and degree bounds. In the recent full-line and segment recognition results of Dobler et al.~\cite{DoblerEtAl} (Theorem 4.1 and Corollary 4.3 in arXiv v3), full-line hardness is established with rank at most three or, separately, with maximum degree at most three. Their simultaneous rank-three/degree-six hardness (Theorem 4.4) is for segments; their strict-segment bound is sixteen (Theorem 4.8). Our full-line theorem imposes both local bounds simultaneously and also exact regularity, three-connectivity and the two named-pattern restrictions. Their terminology for strictness distinguishes overlapping curves, whereas our weak-injective model relaxes unspecified memberships but retains distinct labelled full lines. Our reducedness algorithm addresses the algebra of the incidence equations rather than existence of a real representation. We make no historical firstness claim for the classical forcing identities or for unrestricted universality.

Classical construction orders, including Glynn's spanning-tree method~\cite{Glynn}, motivate our one-closing-flag charts. Liwski and Mohammadi~\cite{LiwskiMohammadi} prove smoothness and irreducibility for inductively connected matroids; our cubic analysis treats closed incidence systems where a closing equation remains. Sturmfels and White~\cite{SturmfelsWhite1990} study rational coordinatization of $11_3$ and $12_3$ configurations; Sink~\cite{Sink} studies the geometry and rational realizations of $10_3$ configurations. Rational realizability in these works should not be confused with reducedness of an actual incidence ideal. Clarke, Masiero and Mohammadi~\cite{ClarkeMasieroMohammadi2024} study liftability, irreducibility and defining equations of associated matroid and circuit varieties. Liwski and Mohammadi~\cite{LiwskiMohammadiNilpotent} study solvable and nilpotent matroids, defined by iterative removal of relatively unconstrained elements. Their combinatorial notion of nilpotence differs from the nilradical of the actual incidence scheme considered here. Descriptions of ideals up to radical do not by themselves determine this nilradical. The projective rigidity matrix and its stresses, including equilibrium and higher-order rigidity, are established tools~\cite{Berman,BermanCounting}. We use a stress to identify the entire tangent space of a cubic realization with a graph circulation space. This correspondence, together with the quadratic charts, yields our nilradical bound and PIT criterion.

Prior nonreduced incidence schemes are known. B\"ohning, Graf von Bothmer and Pignatelli~\cite{BGP} use compositions of central projections to obtain an incidence double point. Corey and Luber~\cite{CoreyLuber} study singular matroid realization spaces; K\"uhne and Larson~\cite{KuehneLarson} describe a twelve-point nonreduced example attributed to them. The latter has a displayed realization ring $\QQ[t]/((t^2-2)^2)$ and enumeration of collinear triples from their displayed coordinates gives maximum point degree five. We make no firstness or minimum-size claim about double points. Our upper result is a uniform regular, connected construction retaining unbounded multiplicity in the actual scheme. There is also a direct algebraic comparison: before projectivizing and imposing the exactness exclusions, our flag equations are bilinear edge equations of the Lov\'asz--Saks--Schrijver type with vector dimension three. Conca and Welker~\cite{ConcaWelker} study radicality and complete intersections for these graph ideals and exhibit nonradical examples. Our bound concerns the exact open of the projective bipartite incidence scheme, where the local independence of distinct neighbours is essential; it is not a radicality assertion for the unrestricted affine graph ideal.

\section{Models and conventions}\label{sec:model}
Let $H=(P,\mathcal L)$ be a finite linear triple system: distinct rows of $\mathcal L\subseteq\binom P3$ share at most one label. Its Levi graph $G$ is bipartite with vertices $P\sqcup\mathcal L$ and edges the prescribed flags. The degree of a point is its number of flags. We call $G$ cubic if every vertex has degree three.

Over a field $k$ put $E=k^3$ (or use the corresponding projective bundles over a base ring). Points are in $\PP(E)$ and named lines in $\PP(E^*)$. The \emph{actual} scheme is cut out in their product by $F_{p\ell}=\ell(p)=0$ on prescribed flags, with all other point--named-line incidences and all point and line coincidences excluded. Write $X_H$ for this open of the closed incidence scheme. We do not take the radical of the incidence ideal. In the \emph{full-matroid} version, every triple of distinct point labels not in $\mathcal L$ has nonzero determinant, and the point configuration has rank three. These are further open conditions. Over a local coefficient ring, any two distinct incident points determine their named line by a cross product with a unit minor. Thus eliminating line variables gives the equivalent point determinant scheme on the exact open, including nilpotents. A projective frame of four labelled points, when specified, gives the product of its framed chart and $\PGL_3$.

For signed instances, write $S_C\subset (\PP^2)^n$ for the scheme with point-diagonal opens, determinant equations for positive clauses $\operatorname{COL}(x,y,z)$, and determinant-unit opens for negative clauses $\operatorname{NCOL}(x,y,z)$. Indexed constraints may be repeated. No condition is imposed on other triples. For named triple systems we use the word exact or strict for the membership convention defining $X_H$, and weak-injective for the convention dropping the forbidden-membership opens but retaining both point and line distinctions and all required memberships. All statements about actual schemes in the compiler are for the exact model. All field-valued drawings can be regarded projectively; over an infinite field a finite configuration can be moved to an affine chart.

The two excluded literal patterns, using numerical point labels, are
\begin{align*}
 P_8&=\{012,345,037,048,136,158,246,257\},\\
 D_{10}&=\{034,067,145,178,253,286,936,947,958,012\}.
\end{align*}
They are respectively the eight named lines of a Pappus antecedent and the ten named lines of a complete Desargues configuration. A copy is an injection of point labels carrying each of its listed triples to a named row; it need not be induced. No statement forbids unnamed geometric occurrences of the classical configurations. In particular the compiler does not impose a bound on the sizes of unnamed matroid flats. The characteristic of the field is stated for each theorem: the whole-scheme compiler uses $2$ invertible, whereas Section~\ref{sec:allfields} gives a characteristic-independent feasibility construction. The nilpotence and reducedness results below are in characteristic zero.

\section{A linear-size signed-collinearity compiler}\label{sec:compiler}
We first prove the feasibility part of the sparsification theorem. The construction uses a primal clause system and then dualizes it. Public points of the primal system become \emph{unnamed} carriers in the output. The latter may contain many labelled points; the degree and line-size restrictions apply to the named incidence graph only.

\subsection{Four literal modules and their assembly}\label{sec:modules}
Choose an edge cover of the $n$ original point labels by $\lceil n/2\rceil$ distinct pairs, for example by pairing consecutive labels and, if needed, joining the last unpaired label to its predecessor. Add an anchor $a$, a negative clause $\operatorname{NCOL}(x_i,x_j,a)$ for each cover pair, and a marker line $M_i=x_i\vee a$ for each original label. For each original or scaffold clause use a separate private block. A string such as $xAB$ denotes a named line with the indicated three labels; the public labels $x,y,z$ in a block are the three input labels of that clause.
\begin{center}
\begin{tabular}{@{}l>{\raggedright\arraybackslash}p{.72\textwidth}@{}}\toprule
Clause & Primal named triples\\\midrule
Negative & $xAB,\ xCD,\ yAC,\ yBD,\ zAD,\ zBC$.\\[2pt]
Positive & $xuv,\ xUV,\ yvw,\ yVW,\ zwu,\ zWU,\ ouU,\ ovV,\ owW$.\\\bottomrule
\end{tabular}
\end{center}
Each private primal point has degree three. Distinct clauses have disjoint private labels and disjoint named-line labels. Call this primal system $J$. Each of its named lines becomes an output point by projective duality. Each of its private points becomes a named output row. The public points of $J$ are instead represented by unnamed dual carriers: each clause contributes two terminals to each of its three public carriers. A marker contributes one point on both the carrier of its original label and the anchor carrier. The scaffold ensures each carrier has at least three distinct terminals, even for $n=2$.

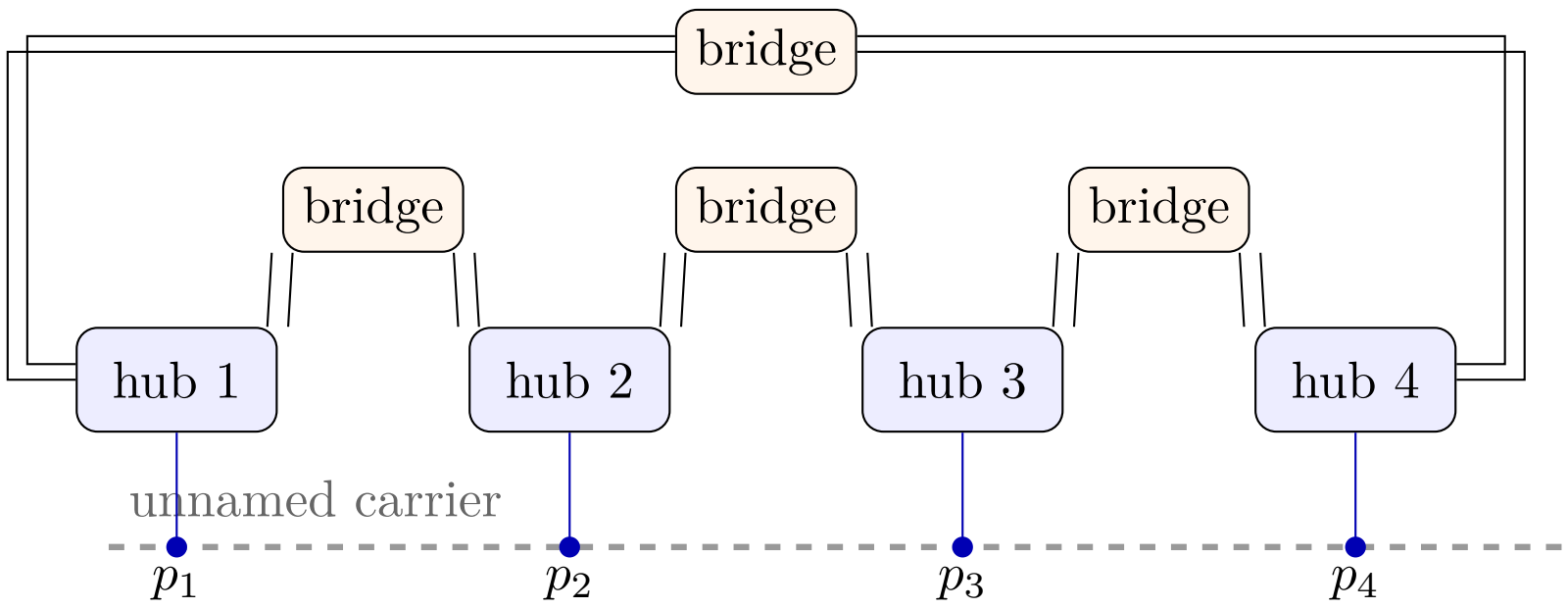
\begin{figure}[htbp]
\centering
\begin{tikzpicture}[x=1.02cm,y=.91cm,>=Latex, every node/.style={font=\small}]
\draw[gray!80,very thick,dashed] (-.45,0)--(9.2,0);
\node[anchor=south west,gray!80!black] at (-.45,.08) {unnamed carrier};
\foreach \x/\i in {0/1,2.6/2,5.2/3,7.8/4}{
 \node[draw,rounded corners,fill=blue!7,minimum width=1.35cm,minimum height=.7cm] (h\i) at (\x,1.24) {hub \(\i\)};
 \fill[blue!70!black] (\x,0) circle(2pt);
 \draw[blue!70!black] (h\i.south)--(\x,0);
 \node[below] at (\x,0) {$p_{\i}$};
}
\foreach \x/\i/\j in {1.3/1/2,3.9/2/3,6.5/3/4}{
 \node[draw,rounded corners,fill=orange!8,minimum width=1.13cm,minimum height=.53cm] (b\i) at (\x,2.5) {bridge};
 \draw ([xshift=-2pt]h\i.north east)--([xshift=-2pt]b\i.south west);
 \draw ([xshift=2pt]h\i.north east)--([xshift=2pt]b\i.south west);
 \draw ([xshift=-2pt]h\j.north west)--([xshift=-2pt]b\i.south east);
 \draw ([xshift=2pt]h\j.north west)--([xshift=2pt]b\i.south east);
}
\node[draw,rounded corners,fill=orange!8,minimum width=1.15cm,minimum height=.55cm] (bc) at (3.9,3.67) {bridge};
\draw (h1.west) -- ++(-.45,0) |- (bc.west);
\draw ([yshift=3pt]h1.west) -- ++(-.32,0) |- ([yshift=3pt]bc.west);
\draw (h4.east) -- ++(.45,0) |- (bc.east);
\draw ([yshift=3pt]h4.east) -- ++(.32,0) |- ([yshift=3pt]bc.east);
\end{tikzpicture}
\caption{Schematic of a carrier ring with four terminals. Each link between a bridge and hub consists of two shared ports, not a new named line. Private geometry is confined to the modules. The carrier is forced by the port axes, but is not named.}\label{fig:compiler}
\end{figure}

We force the terminals of each carrier to be collinear by a cyclic assembly of hubs and bridges. Their complete tables are as follows. A prime on a label denotes a different label, and $-i$ is a signed label rather than a coordinate restriction.
\begin{center}
\begin{tabular}{@{}l>{\raggedright\arraybackslash}p{.72\textwidth}@{}}\toprule
Module & Literal named triples\\\midrule
Hub & $O,i,-i$ for $1\le i\le4$; $(1,2,3),(1,-2,4)$ and their negatives; $Q_j$ with the pair $(1,-3),(2,-3),(1,-4),(2,4),(3,4)$ respectively for $j=0,\ldots,4$, and with the negative of the same pair.\\[3pt]
Bridge & $OXX'$ for $X=A,B,C,D,E$; $ABD,BCE,A'B'D',B'C'E'$; $XYQ_j,X'Y'Q_j$ for $XY=AC,CD,DE,EA$ respectively, $j=0,\ldots,3$.\\\bottomrule
\end{tabular}
\end{center}
The hub has five ports $Q_0,\ldots,Q_4$ of local degree two, with $Q_0$ the root; a bridge has four ports of local degree two. In a cyclic ordering of the terminals of an unnamed carrier, put one hub at each terminal, with its root identified with that terminal. For each consecutive pair of hubs, put a bridge with two ports identified with unused nonroot ports of each hub. Each hub uses two nonroot ports for its predecessor and two for its successor. Fresh module-private labels are used throughout. Clause side-duals and marker points are precisely the shared root labels. This defines $B(C)$, using only the signed list and not any coordinates. Figure~\ref{fig:compiler} depicts one carrier and the distinction between named and unnamed lines.

\subsection{Forcing identities, including weak-injective inputs}\label{sec:force}
We use projective joins and intersections over fields and, when working with schemes, over arbitrary local coefficient rings. Fibrewise distinctions give a unit minor; a basis means a unit determinant. A projective point has a primitive vector lift, and changing such a lift by a unit does not alter any incidence. The following elementary argument will be used repeatedly.
\begin{lemma}[Rank-one axis]\label{lem:rankone}
Suppose $T=I+of$ is invertible, where $o$ is a primitive vector and $f$ a primitive linear functional, and a two-dimensional direct summand $W$ is complementary to the centre direction $Ro$. If $q\in W\cap T(W)$, then $q\in\ker f$. The assertion holds over a local ring, without reduction.
\end{lemma}
\begin{proof}
Write $q=T(w)$ with $w\in W$. Then $q-w=of(w)$ belongs to both $W$ and $Ro$. Complementarity and primitivity give $f(w)=0$ and $q=w$.
\end{proof}

\paragraph{Negative clause.} The four private corners form a projective frame: all six joins are named and distinct. Normalize the corners to $e_1,e_2,e_3,(1,1,1)$, in that order. The diagonal meets are $x=(1,1,0),y=(1,0,1),z=(0,1,1)$, whose determinant is $-2$. Their noncollinearity is therefore forced over $A$ and its fields. This uses no public nonincidence assumption. With boundary normalized to $x=e_1,y=e_2,z=e_3$, all private frames are
\[
 A=(1,b,c),\quad B=(1,-b,-c),\quad C=(-1,b,-c),\quad D=(-1,-b,c),
 \qquad b,c\in R^\times .
\]
Indeed one such frame is the sign frame at $b=c=1$, and the projectivity comparing any two private frames fixes the three diagonal points, hence is diagonal. All required nonzero determinants and nonincidences in this normalized module are products of the two units and powers of two.

\paragraph{Positive clause.} Both private triangles are bases, and $o$ misses each side, since otherwise two of the named centre rays would coincide. With lifts $a_i$ of $u,v,w$ and $o$ of the centre, normalize partner lifts to $b_i=a_i+t_i o$, where $t_i$ is a unit by private distinctness. Define $f(a_i)=t_i$. The map $T=I+of$ is invertible because it takes the first basis to the second. Lemma~\ref{lem:rankone} forces the three corresponding-side meets onto $\ker f$. Each of the six corners lies off that axis, since $f(a_i)=t_i$ and $f(b_i)=\det(T)t_i$ are units. Two different port meets cannot coincide: their common point would be a vertex of one triangle, off the axis. No port equals the centre, since the centre misses the sides. In particular all public injection assertions within this block follow without imposing public exclusions.

\paragraph{Bridge.} Let $a_0,a_1,a_2,a_3$ be lifts of $A,C,D,E$ in order and $d_0$ a lift of $B$. All six joins of these four corners are named (four sides and two diagonals), so every three corners form a basis. The diagonal memberships give expansions
\[
 d_0=c_0a_0+c_2a_2=c_1a_1+c_3a_3
\]
with unit coefficients. Normalize the partners $b_i=a_i+t_i o$ and $e=d_0+w o$. Every opposite pair is independent modulo $Ro$ by distinctness of the rays; the primed diagonal memberships, reduced modulo $Ro$, therefore have the very same coefficients. Subtracting gives $c_0t_0+c_2t_2=c_1t_1+c_3t_3$. This is exactly the single compatibility relation for a functional $f(a_i)=t_i$. The rank-one map $T=I+of$ maps all five private points to their partners, and is invertible because three partner corners form a basis. Lemma~\ref{lem:rankone} forces the four ports onto its axis. Each of the five pairs lies off the axis: on the axis the partner would coincide with the original. This also proves the unit assertions in families.

\paragraph{Hub.} Choose $p_1,p_2,o$ as a basis; distinct named rays justify the choice. Normalize $p_{-i}=p_i+c_i o$ for $i=1,2$. Set $f(p_i)=c_i$ and $f(o)=-2$. Then $T=I+of$ is an involution, takes $o$ to $-o$, exchanges the first two pairs, and preserves every centre ray. The two construction-line pairs force it to exchange the remaining signed pairs: each partner is the unique intersection of the transformed construction line and the corresponding ray. Centre and side are complementary by named-ray distinctness, so Lemma~\ref{lem:rankone} puts all five ports on $\ker f$. The centre is off the axis since $f(o)=-2$ is a unit. After sending the axis to infinity, $T$ is central inversion about its finite centre.

These arguments require only the specified incidences and distinctions of the private objects and named lines. The hub and bridge also have distinct port labels by output point injectivity. They do not need the absence of all unlisted incidences. Adjacent modules share two distinct ports and hence determine the same axis, over the local ring itself. The complete ring of modules determines one carrier.

\paragraph{Universal inverse.} Take any weak-injective realization of $B(C)$ over an allowed field. Dualize its core points and retained rows, and dualize each recovered carrier, obtaining the public primal labels. Negative and positive forcing applies to the primal blocks: private points and named lines are distinct by output injection. It is not necessary to assume that all recovered public points differ from all unrelated private points. Every original label differs from the anchor by a negative scaffold clause. Its marker is therefore the unique join with the anchor. Different marker labels are distinct output points, so their primal joins are distinct. If two original labels coincided, or if their join contained the anchor, those marker joins would coincide. This proves pairwise distinctness and anchor avoidance. Clause forcing now gives every prescribed signed determinant condition. Thus any weak-injective output yields a signed realization.

\subsection{Uniform relative coordinates and nonemptiness}\label{sec:relative}
For completeness we give full module coordinates, because they both justify the forward construction for arbitrary boundaries and will be used to retain scheme structure. We use $R$ for a local coefficient ring in this subsection (distinct from the integer counting terminal occurrences). The negative chart above has two unit parameters.

For the positive clause and bridge, normalize the axis to the line at infinity. The rank-one map has the uniform form
\[
 T=\begin{pmatrix}1&0&\alpha\\0&1&\beta\\0&0&h\end{pmatrix},\qquad
 O=[\alpha:\beta:h-1],\qquad h\in R^\times.
\]
The centre vector is primitive and $T(P)=(P+(\alpha,\beta))/h$ in affine coordinates. No division by $h-1$ is made: elations and nilpotent deformations with $h-1$ nonzero nilpotent are covered by this very chart. Normalize the three positive boundary directions to $(1,0),(0,1),(1,1)$. Its unprimed triangle is
\[
 u=(s,t),\qquad v=(s+d,t),\qquad w=(s+d,t+d),\qquad d\in R^\times.
\]
These side equations and partner recovery describe the complete six-parameter relative chart. The inverse reads $s,t,d$ from the first triangle and
\[
 h=d/(V_x-U_x),\quad\alpha=hU_x-u_x,\quad\beta=hU_y-u_y.
\]
The denominator is a unit. The actual private incidences and all exclusions are exactly an open of this affine space, even if an additional public membership is allowed. For instance, the private-exact rational drawing with $u=(0,0),v=(1,0),w=(1,1),o=(4,1)$ and $U=(-4,-1),V=(-2,-1),W=(-2,1)$ has an extra membership of the horizontal infinity port in the ray $owW$. It must not be thrown away in an entire-output decoder.

For the bridge, normalize the four ports to $(1,0),(0,1),(1,1),(1,\lambda)$ with $\lambda,\lambda-1$ units. In cyclic order the four corners and the diagonal intersection are
\begin{align*}
 A_0&=(s,t),& C&=A_0+d(1,0),&D&=A_0+d(1,b),\\
 E&=A_0+d\left(\frac{b-1}{\lambda-1},\frac{\lambda(b-1)}{\lambda-1}\right),&
 B_0&=A_0+d\frac{\lambda(b-1)}{2b\lambda-b^2-\lambda}(1,b).
\end{align*}
Here $d$ is a unit, and the denominator of the last fraction is a unit since the distinct paired diagonal points are finite. The same uniform $T$ gives their partners. The inverse reads $s,t,d,b$ from $A_0,C,D$ and $h,\alpha,\beta$ from the primed horizontal edge just as for the triangle. This describes the whole relative bridge by an open of affine seven-space. Its fourth-port cross-ratio is fixed boundary data, not an extra parameter.

For the hub put the centre at a finite point $O$ and write $p_{\pm i}=O\pm v_i$. In the normalized frame with root direction $r=(1,0)$ the seven parameters are $O$ (two), $v_1$ (two), and $u,v,\kappa$. Set
\[
 v_2=\frac{\kappa r-(2-u)v_1}{u},\quad
 v_3=(1-u)v_1+uv_2,\quad v_4=(1-v)v_1-vv_2.
\]
This is forced by the two construction rows and the root direction $v_1+v_3$. The denominator $u$ and $\det(v_1,v_2)$ are units. Recover $u=\det(v_1,v_3)/\det(v_1,v_2)$, $v=-\det(v_1,v_4)/\det(v_1,v_2)$ and read $\kappa$ from the root direction equation. The other ports are the directions of the prescribed pairs. Once again every remaining condition is open. All four parameter descriptions and their inverses are valid over local rings; they do not merely parametrize dense subsets of possibly larger relative schemes.

\paragraph{Local exactness for every boundary.} To establish nonemptiness over \emph{every} infinite allowed field, we use finite polynomial certificates for four explicit normalized families. For the negative module use the sign frame with free $b,c$. For the positive module use unprimed $(0,0),(1,0),(1,1)$, centre $(X,Y,1)$ and the homothety $P\mapsto hP+(1-h)(X,Y)$. For the bridge use the shape just displayed with $s=t=0,d=1$, free $b$, and the same homothety. For the hub take $O=(0,0)$, $v_1=(1,0)$, $v_2=(0,1)$, $v_3=(1-u,u)$, $v_4=(1-v,-v)$. Its five ports, in order, have directions
\[
 (u-2,-u),\ (u-1,-u-1),\ (v-2,v),\ (v-1,v+1),\ (v-u,u+v).
\]
The root is normalized by a subsequent affine transformation. All coordinates are homogeneous polynomials after clearing the displayed bridge denominators. For every named row $ijk$ form $L_{ijk}=P_i\times P_j$. Check the required dot products identically. For every point pair, line pair and forbidden membership expand the corresponding cross product or dot product as polynomials in the free parameters. The certificate requires that at least one component contain a coefficient of the form $\pm2^a$, or for the bridge $\pm2^a\lambda^b(\lambda-1)^c$ with nonnegative integer exponents. Such a coefficient is a unit for every legal boundary modulus in every characteristic different from two. In particular the bad event is proper for each fixed modulus, not only for generic $\lambda$.
\begin{center}
\begin{tabular}{lrrrr}\toprule
Module & Required & Point pairs & Line pairs & Forbidden memberships\\\midrule
Negative &18&21&15&24\\
Positive &27&45&36&63\\
Hub &54&91&153&198\\
Bridge &51&105&136&204\\\bottomrule
\end{tabular}
\end{center}
The polynomial expansion algorithm in the accompanying \texttt{check\_local\_nonempty.py} verifies all 150 required identities and the 1091 unit-coefficient certificates from these literal tables and formulas. One may find the coefficients by examining each monomial, dividing out factors $\lambda,\lambda-1$ in the bridge case, and checking whether the remaining integer is a signed power of two. This finite check has no geometric input beyond the four displayed families. Required parameter denominators and homothety nondegeneracy exclude additional proper closed sets. Over an infinite field their simultaneous complement is nonempty. Any three distinct collinear directions, or four with a prescribed cross-ratio, can be normalized as above.

\subsection{Fixed-old extension and same-field realizability}\label{sec:extension}
The local nonemptiness check alone does not suffice for the global construction. We must extend a fixed old configuration, allowing any extra labelled points on an unnamed carrier, and avoid all unwanted old--new incidences. The following argument supplies that quantifier.

For the negative clause the diagonal torus fixing its three noncollinear ports acts densely on each private point and on the pencil of each named line through its designated port. In normalized coordinates all private point coordinates and both relevant line coordinates are nonzero. Consequently every unwanted incidence with a fixed old object, or coincidence with one, is a proper condition in the torus. The three boundary labels have exactly their own required new memberships.

For the positive clause send its axis to infinity, use a finite-centre homothety and the normalized triangle. The three corresponding-side directions are fixed as prescribed; centre-ray directions move nonconstantly when the centre moves. Avoid the finitely many unintended old infinity points by choosing the centre. With directions fixed, a common translation moves every private point throughout the affine plane and every named line through its parallel translates. This excludes each unwanted incidence with an old finite point or line and each line coincidence, without changing the infinity ports. The boundary line itself contains no finite private point. The same argument applies to the bridge: in addition to the four prescribed side directions, the diagonal directions are $(1,b)$ and $(b-\lambda,\lambda(b-1))$. The second is a nonconstant projective function because the determinant of its coefficient matrix is $\lambda(\lambda-1)$, a unit. Choose the shape avoiding old infinity directions for these diagonals, then choose the homothety centre to avoid forbidden ray directions, then translate. These avoidance conditions are proper on the same integral parameter space as local exactness.

For the rooted hub take a locally exact template, normalize the axis to infinity and the root to its specified direction. The affine group preserving that direction moves every other port direction and every named-line direction other than the root through a dense open of the line at infinity. Exactness of the template ensures that only the prescribed rows have the root direction. Thus fresh ports can avoid every old infinity point and every trace of an old named line, and the named directions can avoid all unwanted old infinity points. The common translation completes the avoidance for finite objects. In each case one can also protect a finite set of old unnamed carrier lines from equality with new named lines: translations are sufficient for any finite affine line, and the current axis is not a named line of the new body. All these choices are over the original infinite field. The parameter spaces used in the construction are integral; finitely many proper closed conditions cannot cover them, and a nonempty polynomial open in affine or rational coordinates has a rational point over an infinite field.

Given a signed realization, choose the anchor avoiding every original pair join and draw the markers. Add all primal clauses using the first two extension arguments, leaving the old drawing fixed at each step. Dualize the drawing and retain the named triple lines corresponding to private primal points. Each original point has become an unnamed carrier, and it cannot coincide with a retained named line since it is distinct from every private primal point. Construct all rooted hubs first, selecting fresh nonroot ports and protecting the old points, lines and carriers. Then insert the bridges with all four prescribed boundary ports, using the bridge extension argument even when other old points lie on the axis. The last cyclic link is just another fixed-boundary bridge; it imposes no new equation. The result is strictly exact. This proves the forward implication over every infinite field of characteristic different from two. Section~\ref{sec:force} proves the converses, including for weak-injective realizations.

\subsection{Size, connectivity and excluded named patterns}\label{sec:structure}
The following counts follow from the literal tables. Each designated port has local degree two. Every hub or bridge row contains at most one port.
\begin{center}
\begin{tabular}{lrrl}\toprule
Module & Points & Rows & Point degree histogram (local)\\\midrule
Dual negative &6&4&$2^6$\\
Dual positive &9&7&$2^6,3^3$\\
Hub &14&18&$2^5,4^1,5^8$\\
Bridge &15&17&$2^4,3^2,4^8,5^1$\\\bottomrule
\end{tabular}
\end{center}
Here an exponent in a histogram counts points. The dual tables are obtained by listing the three primal line indices through each private label. Two different module rows can share at most one point: a hub and an incident bridge share two ports but each of their rows contains at most one; a clause shares only one root with each incident hub. This proves linearity. A shared port is in exactly two modules and has total degree four. There are $R=6(q_++q_-)+2n$ terminal occurrences, hence $R$ hubs and $R$ bridges. The number of shared relay points is $4R$, and the numbers of private hub and bridge points are $9R$ and $11R$. Thus the uncompleted output has
\begin{align*}
 N&=9q_++6q_-+n+24R,& M&=7q_++4q_-+35R,\\
 N_3&=3q_++2R,&N_4&=6(q_++q_-)+n+13R,&N_5&=9R.
\end{align*}
In particular it has at least three degree-three points. All counts are linear in the signed input size.

\paragraph{Connectivity.} In each local module Levi graph suppress its local degree-two port vertices (replace a port by the edge joining its two row neighbours). The four resulting cores have respectively 4, 10, 27 and 28 vertices; each is three-vertex-connected. These finite facts can be verified directly from the tables by testing every deletion of zero, one or two vertices. The accompanying structural verifier additionally checks the unsuppressed local graph: after deleting at most two vertices, all surviving core vertices remain in a single component, and a surviving port is disconnected from that component precisely when both its local neighbours have been deleted. This direct check avoids a potentially invalid inference about simultaneous deletions of a suppressed port and a core vertex.

Consider the module multigraph, with a vertex per module and one edge for each shared port. Deleting at most two global Levi vertices destroys at most two such links. A deleted port destroys one link; destroying a link by deleting both its row neighbours on one side uses two deletions, and linearity prevents that same pair from destroying another port of the module. Each remaining port is incident with some surviving core. It is therefore enough that the module multigraph be three-edge-connected. A cut splitting a doubled hub--bridge cycle crosses at least four links. Otherwise contract each carrier ring. Put the anchor outside a nontrivial cut. If the inside contains a nonempty set $X$ of original variables, marker links contribute $|X|$, and each scaffold pair meeting $X$ contributes at least two crossing links to its negative clause vertex, whichever side contains that vertex. This gives at least three. If the inside contains only clause vertices, each contributes all six of its incident links. This proves the desired connectivity after every two global Levi deletions. The Levi graph has line vertices of degree three, so its vertex connectivity is exactly three.

\paragraph{Named-pattern exclusion.} A named copy is injective on point labels and sends every pattern triple to a named row; the copy need not be induced. In a purported copy that uses a hub or bridge row, let $I$ be the nonempty subset of pattern rows mapped into that module. The boundary $\partial I$ comprises the labels occurring on both sides of the partition. Every such label must map to a port of the module. This reduces the exclusion proof to a constant-size enumeration of masks. The enumeration is specified here to make its finite content reproducible. For each nonempty $I$ reject if $|\partial I|$ exceeds the port count. Otherwise assign rows in $I$ successively to distinct target rows, trying all six bijections of their labels, maintaining a partial injective point map with boundary labels restricted to ports. Backtrack if the map is inconsistent; accept a mask if a complete assignment exists. The order of assignment is immaterial (one can use fewest remaining candidates first). The actual results are
\begin{center}
\begin{tabular}{llrrr}\toprule
Module&Pattern&Boundary too large&No embedding&Admitted\\\midrule
Bridge&$P_8$&232&23&0\\
Bridge&$D_{10}$&1002&21&0\\
Hub&$P_8$&184&71&0\\
Hub&$D_{10}$&942&71&10\\\bottomrule
\end{tabular}
\end{center}
All ten admitted masks omit precisely one row, whose three labels lie on the boundary. For a positive control adding $Q_0Q_2Q_4$ to the hub admits a $D_{10}$ copy (a literal witness is in the certificate). But no exterior row of $B(C)$ meets any one hub in three distinct ports: an adjacent bridge row uses at most one, and the clause or another hub meets it only at the root. Thus none of the admitted masks extends to a global copy. No bridge row can occur, and no hub row can occur. All remaining rows belong to disjoint dual clause blocks with only four or seven rows, whereas the two connected patterns have eight and ten rows. This proves both exclusions for the entire construction, not just for test instances. The structural checker also verifies the local counts and the mask enumeration independently of the geometric formulas.

\section{Exact degree five and decision complexity}\label{sec:hardness}
Take nine copies of $B(C)$, indexed by $(i,j)\in\{0,1,2\}^2$. For each old point $p$ of degree four add the three row triples $((p,0,j),(p,1,j),(p,2,j))$; for each degree-three point add these and the three column triples $((p,i,0),(p,i,1),(p,i,2))$. Degree-five points need no new row. Every copied point has degree five, and the new counts are $9N$ points and $9M+3(5N-3M)=15N$ rows. No identification of labels between layers is made. This is the exact-five system of Theorem~\ref{thm:hardness}.
\begin{figure}[htbp]
\centering
\begin{tikzpicture}[x=2.1cm,y=1.12cm]
\foreach \i in {0,1,2}{\draw[blue!65!black,thick,dashed] (-.24,\i)--(2.24,\i);\draw[orange!80!black,thick,dotted] (\i,-.24)--(\i,2.24);}
\foreach \i in {0,1,2}{\foreach \j in {0,1,2}{\node[fill=white,draw,rounded corners,minimum width=1.28cm,minimum height=.55cm] at (\i,\j) {$B_{\i,\j}$};}}
\end{tikzpicture}
\caption{Nine-layer feasibility completion. A point with one missing incidence uses the row direction; a point with two uses both directions. A drawn grid link represents all corresponding triples for that row or column, not an identification of different old point labels.}\label{fig:padding}
\end{figure}
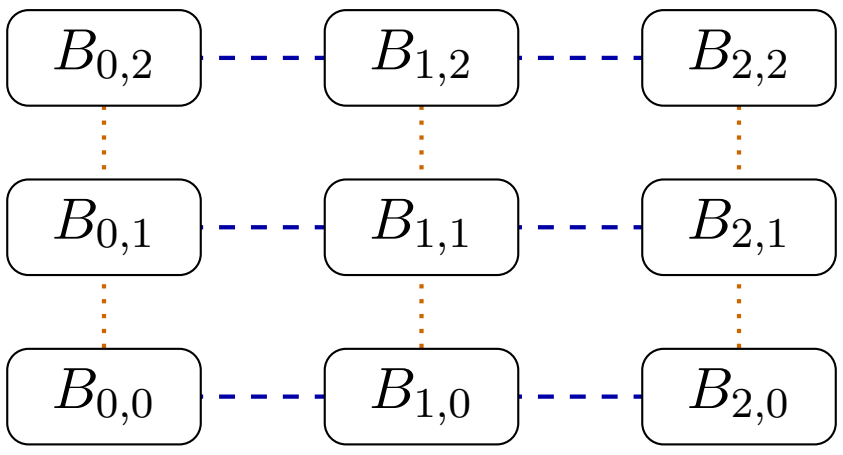

Choose an affine chart containing all old points. If $p$ has old coordinates $P$, place its copy in layer $(i,j)$ at $P+s_iU+s_jV$, where $s_0,s_1,s_2$ are distinct scalars and $U,V$ are freely chosen independent vectors. The added incidences then hold. Every unwanted cross-layer old-line membership or point collision is proper: for distinct layers the translation difference is a nonzero linear function of $U,V$. New rows have direction $U$ or $V$ and can avoid every original pair direction and old named-line direction. More explicitly a row for $P$ at level $j$ contains a different point $P'+s_iU+s_{j'}V$ only if $\det(P'-P+(s_{j'}-s_j)V,U)=0$. For $j'\ne j$ this is a nonzero polynomial in the free vectors; for $j'=j$ and $P'\ne P$ it is a nonzero linear function. The symmetric argument handles columns. Coincidence of two distinct rows of the same direction is excluded by the same determinants, and different directions give distinct lines. This finite list of proper conditions can be avoided over any infinite field. Restriction to one layer takes any strict or weak-injective completed output back to an output of $B(C)$, proving the equivalence.

Linearity is preserved by the disjoint layers and the connector rule. Every new row belongs to no Berge triangle (three rows with three distinct pairwise intersection labels): two old rows touching it at different points would be in distinct layers and disjoint; two new rows meeting an old row at different points correspond to different old labels and are disjoint; three new rows for the same old point come from a bipartite row/column intersection graph. Both forbidden patterns are connected and every row of either belongs to a Berge triangle, as is checked immediately from their literal lists. Hence a forbidden copy must lie inside one layer, which is impossible. For connectivity, after at most two global Levi deletions every old layer remains connected and nonempty. For each row or column of the layer grid there are at least three vertex-disjoint candidate connecting triples corresponding to three distinct old degree-three points. One is intact. The grid connections join all nine layers; every other surviving link-row vertex has at least one surviving point neighbour. This proves three-connectivity and the structural restrictions.

\paragraph{Real complexity.} Kim, de Mesmay and Miltzow prove $\exists\mathbb R$-completeness of rank-three real matroid representability~\cite{KimMesmayMiltzow}. Simplify the matroid by deleting loops and retaining a representative of each parallel class; realizability is unchanged. Record dependent triples as positive clauses and basis triples as negative clauses. This complete signed list is polynomial in the size of the rank-three matroid input and determines realizability of the simple rank-three source. Applying the compiler and completion is linear in the resulting list. Membership in $\exists\mathbb R$ follows by homogeneous real point and line variables with nonzero-vector and distinction inequalities, required dot-product equations, and, for the strict variant, nonincidence inequalities. Every finite injective projective configuration can be moved into an affine chart containing all points; every named line has a point in the chart and is a full affine line. Conversely affine realizations are projective realizations. This proves the characteristic-different-from-two case of Theorem~\ref{thm:hardness}. Section~\ref{sec:allfields} extends feasibility to every infinite field. We assert no hardness at maximum degree three or four, and no hardness for the stronger class of full matroids with all nontrivial flats of size three.

\section{A characteristic-independent feasibility compiler}\label{sec:allfields}
The invertibility of $2$ is needed for the whole-scheme normal form above, but not for bounded-degree feasibility. We now give a second, field-independent combinatorial compiler. Its construction is uniform even when the characteristic is not specified in advance. We do not assert a whole-scheme comparison in characteristic two.

\begin{theorem}[All infinite fields]\label{thm:allfields}
There is a linear-size, linear-time transformation from signed collinearity on $n\ge2$ labels to linear, three-uniform, exactly five-regular incidence systems with three-connected Levi graph and no named $P_8$ or $D_{10}$, preserving both strict and weak-injective realizability over every infinite field, including characteristic two.
\end{theorem}
\begin{proof}
Keep the positive clause, bridge, carrier rings, scaffold and marker lines of Sections~\ref{sec:compiler}--\ref{sec:hardness}. Change the negative primal clause to the following eleven lines; $A,B,C,a,b,c,O,W$ are private points and $x,y,z$ are the public ports. Lowercase $a,b,c$ here are private labels local to this clause.
\[
 ABx,\ abx,\ BCy,\ bcy,\ CAz,\ caz,\ OAa,\ OBb,\ OCW,\ cWx,\ Wy.
\]
The final line is binary in the primal. Every private point has degree three; consequently the dual has eight named triple rows. Its points corresponding to $OAa,OBb,OCW$ have degree three without a hub; the binary $Wy$ has one private member and a public port, so its dual has degree three after its hub is attached. Every other port has two private members and becomes degree four. The port occurrence counts for $x,y,z$ are $3,3,2$. All local rows are distinct and the dual is linear.

\paragraph{Soundness.} The first three unprimed side joins and the three centre lines force $(A,B,C,O)$ to be a projective frame, by distinctness of the private points and named primal lines. Normalize $A=e_1,B=e_2,C=e_3,O=(1,1,1)$. The first two centre lines give $a=(\alpha,1,1)$ and $b=(1,\beta,1)$, since $a\ne A$, $b\ne B$. Write $c=(\gamma,\delta,\phi)$. The line $OCW$ is distinct from $cWx$ and $W\ne c$, hence $c\notin OCW$ and $\gamma-\delta\ne0$. The primed triangle has three distinct side lines, so its determinant
\[
 \Delta=\alpha\beta\phi-\alpha\delta-\beta\gamma+\gamma+\delta-\phi
\]
is nonzero. The public points are the corresponding side meets, since the relevant named primal lines are distinct. With homogeneous lifts they are
\[
 x=(\alpha-1,1-\beta,0),\quad y=(0,\beta\gamma-\delta,\gamma-\phi),\quad z=(\gamma-\alpha\delta,0,\phi-\delta).
\]
Direct expansion gives $\det[x\ y\ z]=(\gamma-\delta)\Delta$. Thus $x,y,z$ are noncollinear in every characteristic. The proof does not use forbidden incidences involving public labels, so weak-injective decoding and the marker argument remain valid.

\paragraph{Universal extension.} In the displayed generic chart set
\[
 W=OC\cap cx=\bigl(-\alpha\delta-\beta\gamma+\gamma+\delta,
 -\alpha\delta-\beta\gamma+\gamma+\delta,-\phi(\alpha+\beta-2)\bigr).
\]
The named incidences are identities. To verify existence over all infinite fields, expand the cross products of every pair of labelled points, the cross products of every pair of named line covectors, and all forbidden point--line products. Also test the boundary determinant and the 24 determinants consisting of two boundary points and one private point. For each event at least one component is a nonzero polynomial modulo every prime (a coefficient $\pm1$, or joint coefficient gcd one, suffices). This is a finite integer-polynomial certificate on the five free parameters. There are 32 required memberships and 224 nonvanishing events including the extra 25 tests. The companion program \texttt{check\_field\_compiler.py} explicitly expands and verifies every event, with no sampling. The extra determinants ensure that each private point has three nonzero coordinates in the public frame. A projectivity sends the three boundary points to any prescribed noncollinear triple. Its pointwise diagonal stabilizer then moves every private point densely in the open coordinate torus and every named line densely among lines with its same zero-coordinate pattern. A line with one public label has exactly that one zero coefficient in the public frame; a line with no public label has none. This makes every unwanted incidence or coincidence with a fixed old drawing a proper exclusion, by the same argument as for the odd-characteristic quadrangle. The two constructions do not need the same parameter charts. In particular the fibre statements in Section~\ref{sec:global} are not being extended by this replacement.

The positive clause and bridge coordinate templates from Section~\ref{sec:relative} work without inverting two. For each exclusion in those templates, the coefficient test can use $\pm1$ in the positive clause and $\pm\lambda^i(\lambda-1)^j$ for the bridge, where $i,j\ge0$. The companion program redoes all 144 and 445 original exclusion tests with this stronger criterion, as well as the requisite homothety and diagonal denominator tests. Thus the uniform four-port bridge and the finite-centre homothety attachment argument remain valid in characteristic two.

\paragraph{The hub in characteristic two.} The literal hub table does not change. The same rank-one involution proof still works: $T=I+of$, $f(o)=-2=0$, and $T^2=I$; its centre lies on the axis. Use the affine translation by $(1,0)$ in characteristic two, with $O=(1,0,0)$ on the axis at infinity. For independent parameters $a,u,v$ take
\[
 p_1=(0,0),\quad p_2=(a,1),\quad p_3=(au,u),\quad p_4=((a+1)v,v),\qquad p_{-i}=p_i+(1,0).
\]
The five ports at infinity are the respective directions of the five literal side pairs of the hub (difference equals sum in characteristic two). The two construction triples and their translates hold identically. Over $\mathbb F_2[a,u,v]$, all 54 required incidences are identities and each of the 442 forbidden events has a nonzero coefficient; the same certificate program checks every one. The four centre rays and the other named lines therefore admit an exact template over any infinite characteristic-two field. This time the centre is also an infinity label; it is distinct from all five ports. A root-fixing affine transformation moves every other infinity label and every nonroot direction densely among the other directions. Choose them avoiding old infinity labels and the infinity traces of old named lines. Common affine translation then handles every finite point and every named line. No private label is forced onto an old named line; the carrier itself is unnamed. Thus the fixed-old attachment works in this case as well. The odd-characteristic hub remains the earlier central-inversion template. The forcing argument is identical in both cases.

\paragraph{Structure.} The negative block's dual rows, with its eleven primal rows indexed $0,\ldots,10$ in the displayed order, are
\[
 046,\ 027,\ 248,\ 678,\ 156,\ 137,\ 359,\ \{8,9,10\}.
\]
The ports are $0,\ldots,5,9,10$. For clarity the exceptional local cuts are verified as follows. Enumerate the 19 local Levi vertices (eleven point vertices and eight row vertices), delete any zero, one or two, and compute connected components. Every component containing a remaining nonport vertex or a row vertex contains a surviving port. At most as many port links as deletions are lost (a link is lost locally if its port or all its row neighbours are deleted). The surviving core vertices are connected except for the two double deletions consisting of point 8 and either row 359 or point 9. In those two cases all surviving core pieces have surviving ports. These checks, using the displayed list, and the absence of a full $P_8$ embedding in the eight rows, are reproduced by the companion program. For $D_{10}$ the block is too small. The hub/bridge mask proof of Section~\ref{sec:structure} applies unchanged, since each exterior row still meets one hub in at most one label; thus no forbidden pattern can use a hub or bridge row. The remaining clause blocks are disjoint and each excludes the patterns.

For connectivity, if the deleted vertices do not split a negative core, the module multigraph proof applies: at most two links are lost, including the possible degree-one local port. The bound holds even when two row deletions occur in a negative module, by the local check. Cuts splitting a carrier ring cost four links, cuts separating only clause modules cost at least six, and the marker/scaffold cut estimate remains valid because each public member of a scaffold clause has at least two links. If a negative core splits, both deletions were internal to it or were its own shared ports; no marker is deleted. All carrier ring cores are connected, all marker links survive, and every piece of the affected block attaches to this connected union through a surviving port. All other clauses attach as well. This proves Levi three-connectivity of the whole uncompleted output. All degrees lie in $\{3,4,5\}$ and the number of degree-three points is at least three. The marker/ring construction uses $8q_-+6q_++2n$ terminal occurrences, so size remains linear. Finally apply the same nine-layer feasibility completion of Section~\ref{sec:hardness}. Its translation and grid-connectivity proofs use only infinitude of the field, not invertibility of two. All conclusions follow.
\end{proof}

\section{Witnessed forcing and arithmetic of the ground field}\label{sec:forcing}
An existence reduction alone does not imply hardness of a \emph{nonvacuous} incidence implication, since a witness for its hypotheses must be supplied. Here we recover a rational permanent branch while making the counterexample branch equivalent to arbitrary polynomial feasibility. The source arithmetic can use ordinary signed collinearities of unrestricted degree, because the geometric sparsifier then imposes the degree restrictions.

\begin{theorem}[Rationally witnessed universal collinearity]\label{thm:witnessed}
For every explicitly sparse integer polynomial $p$ with binary-encoded coefficients and exponents there is a polynomial-time construction of an exact linear three-uniform incidence system $H_p$, a proper unlisted target triple $T_p$, and a polynomial-bit rational strict drawing $W_p$ of $H_p+\{T_p\}$. Over every characteristic-zero field $K$,
\[
 H_p\models_K\operatorname{COL}(T_p)\quad\Longleftrightarrow\quad p\text{ has no zero in }K.
\]
The antecedent $H_p$ can be taken exactly five-regular and three-connected with no named $P_8,D_{10}$. The target-added system is still linear, three-uniform and excludes the same patterns, but its three target degrees increase to six. Alternatively the uncompleted version and its target-added version both have maximum degree five (without claiming three-connectivity of that uncompleted version). In particular the rationally witnessed universal-collinearity decision problem is $\mathrm{co}\text{-}\exists\mathbb R$-complete even with the stated restrictions on the antecedent.
\end{theorem}
\begin{proof}
We give the signed arithmetic frontend, a bit bound for its rational witness, and the query transfer. These are separate from the scheme-universality arguments.

\subsection{A permanent branch and a signed arithmetic frontend}\label{sec:selector}
Write $p=p_+-p_-$ with nonnegative integer coefficients in $p_+,p_-$. Impose on virtual scalars $x,w$ the equations
\[
 w^2+2=3w,\qquad 2p_+(x)+wp_-(x)=2p_-(x)+wp_+(x).
\]
These say $(w-1)(w-2)=0$ and $(2-w)p(x)=0$. The branch $w=2$ always exists, with a rational choice $x=0$, while $w\ne2$ exists precisely when $p$ has a zero. Binary powering and addition chains yield a polynomial-size arithmetic system of additions, multiplications, constant assignments and equalities, using fresh output wires. For $x^{2^m}\pm2$ it has size $O(m)$.

For every virtual wire $v_i$, introduce two physical wires $u_i,r_i$ with $v_i=u_i-r_i$. For virtual addition and multiplication use, respectively,
\begin{align*}
 u_z+r_x+r_y&=u_x+u_y+r_z,\\
 u_z+u_x r_y+r_x u_y&=r_z+u_xu_y+r_xr_y.
\end{align*}
Write each of these relations using separate ordinary addition/multiplication gates, with equal left and right sums implemented by a common physical output wire. A virtual equality is $u_x+r_y=u_y+r_x$; virtual zero is $u_i=r_i$; virtual positive constant $c$ is $u_i=r_i+c$. Physical positive integers are generated from a unit wire $e$ by binary additions, and $e^2=e$ forces $e=1$ once the physical domain excludes zero. Equality of physical wires is implemented by using the same wire for both, or by copying between their separate registers. All physical scalars will avoid $0,-1$. The reason for introducing independent shifts is that, once a virtual solution $v_i$ is fixed, $r_i$ and $u_i=r_i+v_i$ are shift variables and shifted variables. Every auxiliary physical value in these gate equations is a positive integer or a polynomial of degree at most two in the shifts whose highest-degree part is nonzero with nonnegative integer coefficients. Auxiliary partial sums and products are not fed into later virtual gates; later virtual gates use their own $u_i,r_i$ wires. Thus these highest parts are independent of the virtual solution and cannot cancel in characteristic zero. The same applies after adding one to a physical value. Finite polynomial avoidance chooses shifts for which no physical scalar is $0$ or $-1$. This does not remove any virtual solution. Constants remain positive integers. Conversely subtraction of the physical equations recovers exactly the virtual equations.

Here are literal signed-collinearity gadgets for the physical arithmetic. Each register has four distinct labels on a line with projective parameter values $-1,0,\infty,s$, where $s$ is the physical scalar. Use disjoint standalone registers for all physical wires and independent frame copies for all occurrences in gate gadgets. In a gate, labels explicitly shared by its register frames are intentional.

\paragraph{Multiplication.} Normalize a private frame to $H=(1,0,0), V=(0,1,0), O=(0,0,1), P=(1,-1,1)$ by imposing noncollinearity of all four frame triples. Put $X_0=HV\cap OP$, $Y_0=VO\cap HP$, $Z_0=OH\cap VP$ by their two positive collinearities each. The data $X,Y,Z$ lie on $HV,VO,OH$ respectively; their ordered $(-1,0,\infty)$ marks are $(X_0,V,H),(Y_0,O,V),(Z_0,O,H)$. In the normalized coordinates
\[
 X=(x,1,0),\qquad Y=(0,y,1),\qquad Z=(-z,0,1).
\]
The sole equation triple $XYZ$ says $xy=z$. All frame and data labels are distinct when the physical values avoid $0,-1$. This is a signed system: no other collinear triple needs to be excluded unless explicitly required to define a frame.

\paragraph{Addition.} Use a separate frame $H=(1,0,0), V=(0,1,0), O=(0,0,1), P=(-1,2,1)$. Set $A=HO\cap VP$, $B=HP\cap VO$, $M=OP\cap AB$, $C=HM\cap VO$. Each meet is imposed by two positive triples. These four points have affine coordinates $A=(-1,0), B=(0,2), M=(-1/2,1), C=(0,1)$, respectively. Put data points $X,Y,Z$ on $HO,HB,HM$ with respective ordered marks $(A,O,H),(P,B,H),(M,C,H)$. In this frame the data have coordinates $(x,0),(y,2),(z/2,1)$. Their collinearity is $x+y=z$, as a determinant calculation gives. All labels are distinct for physical values outside $\{0,-1\}$. The frame inequalities and specified joins/meets give this normalization in every realization, not only in the chosen drawing.

\paragraph{Copying.} For each occurrence in a gate, connect its register to its standalone wire register, preserving the ordered three marks and the data. We give a short projective two-perspectivity construction; intermediate labels are never reused as endpoints. If $A(h)=h_0A_0+h_1A_1$ and $B(h)=h_0B_0+h_1B_1$ are rank-two homogeneous parametrizations of the two carriers (with identical four ordered parameters), set
\[
 d_0=A_0-\lambda B_0,\quad d_1=A_1-\lambda B_1,\quad E_\lambda=\PP\langle d_0,d_1\rangle.
\]
Choose the initial standalone and gate frames independently by generic projective transformations. Every carrier from one such block contains no label from another block. In particular the intersection of two copy endpoint carriers, which come from different blocks, is not labelled. Choose $\lambda\ne0$ so $E_\lambda$ is a genuine line missing all old labels. To justify this choice, a common parameter and projective-coordinate normalization writes $A(t)=(t,0,1)$, $B(t)=(0,at+b,ct+d)$ with $ad-bc\ne0$. The line covector is, up to scale,
\[
 (\lambda a-\lambda^2(ad-bc),\ 1-\lambda d,\ \lambda b).
\]
A label $(u,v,w)$ on this line for all $\lambda$ would have $u=v=0$ and, if $b\ne0$, $w=0$. If $b=0$ it would be the unlabelled endpoint intersection. Thus each old label excludes only finitely many choices. With independent $\alpha,\beta$ set $k=1-\alpha\beta$, $C=d_0+\beta d_1$, $D=\alpha d_0+d_1$ and
\begin{align*}
 Q(h)&=kA(h)-C(h_0-\alpha h_1)\\
     &=\lambda kB(h)+D(h_1-\beta h_0).
\end{align*}
The second expression is an identity by expansion. The four intermediate $Q$ labels are collinear because this is a rank-two parametrization: $k\ne0$ and $C$ is off the source carrier; similarly $D$ is off the target. Neither centre is on the intermediate line, and $C,D$ are distinct because $k\ne0$. Choose the centres off all endpoint carriers and avoid old labels. For a fixed parameter $h$, as $C,D$ vary independently along $E_\lambda$, the meeting point of $A(h)C$ and $B(h)D$ ranges over a dense open of the plane: a general point determines both centres, which are then distinct. Hence every new $Q(h)$ can avoid all old labels and all original endpoint carriers. The new centres can also avoid those carriers, since $E_\lambda$ misses their labelled marks. This preserves the isolation of endpoint carriers for subsequent copies. The constraints are the collinear intermediate quartet, the eight centre--endpoint--intermediate triples, and the noncollinearities saying the appropriate centres lie off each projection's input and output carriers. The four intermediate labels and both centres are fresh. In any signed realization the two genuine perspectivities enforce equality of the ordered projective parameters. Conversely the formulas extend any equal parameters. This proves composition with arbitrary repeated wire values; even within a gate repeated operands use distinct occurrences copied from the common standalone register.

Finally add an independent addition frame for the query $r_w+2=u_w$, with its three registers copied from the corresponding physical wires. Omit the sole equation triple $XYZ$ in this frame. Its labels $X,Y,Z$ constitute a source target $T$. Their collinearity is equivalent to $w=2$. The source signed system $C_p$ therefore admits realizations over every characteristic-zero field, and a noncollinear target realization exists precisely when $p$ has a zero. The source is polynomial in the encoded polynomial length and is independent of the solution chosen.

\subsection{A sparse geometric query transfer and exact-five padding}\label{sec:query-transfer}
Use the odd-characteristic compiler of Section~\ref{sec:compiler}, but give each of the three source target labels two additional terminal occurrences on its recovered dual carrier. They are denoted $u_i,v_i$ for $i=0,1,2$. With a fresh point $s_i$ for each pair of consecutive indices modulo three, insert the six rows
\[
 \{u_i,u_{i+1},s_i\},\quad\{v_i,v_{i+1},s_i\}\qquad(i=0,1,2).
\]
They constitute one additional block. Include $u_i,v_i$ as hub roots in the corresponding carrier rings. Their output degrees are four and each $s_i$ has degree two. The target is $T_p=(s_0,s_1,s_2)$. In a strict output the decoder recovers the three source labels. Both triangles of the query block are genuine (their named side lines are distinct), and their corresponding sides have distinct named meets $s_i$. No corner is the concurrence point of the three carriers if they concur: a named side through that corner and the next corner would equal an unnamed carrier containing five hub ports, impossible in an exact drawing. A collinear target axis cannot contain a triangle corner, by named exclusions on its two sides. Desargues and its converse therefore apply: the $s_i$ are collinear exactly when the three lines joining corresponding corners concur. These lines are precisely the three recovered carriers. Projective duality makes their concurrence equivalent to collinearity of the source target. No restriction of the source is being tested on just a selected realization branch.

For forward extension, choose the six corners independently on the three distinct recovered carriers, and take the three side meets. Each triangle is a basis for generic choices: joining points on two distinct carriers gives a dense family of lines, and a generic third point on its carrier avoids the join. Corners avoid old labels, old named lines and other carriers; the current carriers are distinct from all old named lines. Each side join varies densely in the dual plane and each $s_i$ varies densely in the plane by varying the two corresponding joins. Thus mixed incidences with old objects and carrier equality can be avoided. A corner lies on no unintended side of the other triangle for generic choices; the two triangles individually have no collinear corners. An unintended incidence of a side meet on a noncorresponding side would identify it with a corner, so it too is excluded by the generic choices. Two meets cannot coincide, since they would then equal a shared corner of each triangle, violating corner distinction. All these conditions are polynomial nonvanishings on an integral product of line parameters. If the three carriers concur, one may in particular choose the second triangle as the image of the first under a rank-one collineation with this centre and arbitrary generic axis. For an axis avoiding the centre, the chosen collineation preserves the three rays and the three side meets belong to its axis. Varying the axis shows that the extra condition for the target line to miss every old point is proper, and it also misses all six corners generically. This proves that the target may be protected as an exact named line in the positive branch. The local and old/new exclusion opens have nonempty simultaneous intersection in the independent corner parameter space. Now attach all hubs and bridges in the usual order, protecting the target line in the positive branch (then omit that row from the antecedent). Thus every source realization lifts, including both query outcomes. In the root branch no target row is needed. The proof concerns strict forcing; it does not require the decoder to preserve all unspecified public incidences.

All named rows remain triples and linear. In the query block no two of the target labels belong to a common row. The uncompleted maximum degree is five, even after adding the target row. The hub and bridge boundary-mask proof still applies, and the remaining private clause and query blocks have at most seven rows, including a possible target row. Thus both forbidden patterns are absent. The target is proper in both branches, and the positive witness is strict even with that row added.

For exact regularity, use 27 copies indexed by $\{0,1,2\}^3$. An old label of degree $d\in\{2,3,4,5\}$ receives a triple along each coordinate line of the first $5-d$ coordinate directions. This adds exactly $5-d$ incidences to each copy. Use affine translations of the old drawing by $\sum_{j=1}^3 t_{i_j}U_j$, with $t_0,t_1,t_2$ distinct and three free two-vectors $U_j$. Pairwise nonparallel directions are enough; no three-way linear independence in the plane is required. The same determinant argument as in Section~\ref{sec:hardness} excludes every unwanted old/new incidence, collision and line equality: a difference in a second coordinate yields a nonzero coefficient of the corresponding independent vector variable in the determinant with $U_j$; otherwise the nonzero old-point difference supplies it. Thus the output is exact by finite avoidance and decodes by restriction to one layer. Protect the target line in the distinguished layer in the positive branch; across different layers every additional point on that line is again a proper exclusion. The completed antecedent has $27N$ points and $45N$ rows. Naming the target in the distinguished layer adds one to its three degrees only. No connector row belongs to a Berge triangle even after adding that target: two old rows touching it at different points are in disjoint layers; two new rows touching an old row at different points correspond to different labels; and a triangle of three grid-coordinate rows with distinct intersection labels would require a closed walk with three changes of coordinates, each in a single coordinate. Every changed coordinate must change at least twice, so this is impossible unless all three changes are in the same coordinate, in which case the three rows are not distinct. The forbidden-pattern exclusions follow.

For connectivity, the query's six row vertices, after suppressing the six degree-two terminal vertices and three degree-two meet vertices, form the triangular prism. Direct deletion of any zero, one or two of the 15 unsuppressed local vertices leaves all surviving row vertices in one component, and the only detached surviving point labels are those with both their row neighbours deleted. The six terminal links therefore fit the same module multigraph proof as before, and every layer's surviving core and ordinary labels are connected except possibly a side-meet label with both its query rows removed. This finite local deletion property is checked by the companion program. Across the entire 27-layer system, with at most two deletions, at most two candidate connectors for any grid line can be unusable (a deleted connector node, deleted endpoint, or such a detached side-meet label). Every grid line has at least three disjoint candidate connectors using $s_0,s_1,s_2$. A remaining intact connector between attached labels joins the three corresponding layer cores. The grid is connected, all other surviving connector rows attach, and even a detached surviving meet label attaches through one of its intact coordinate rows to the other layers. Therefore the completed Levi graph is three-connected. These arguments establish the uniform structural claims for the antecedent, and adding one target row preserves connectivity.

\subsection{Polynomial-bit rational witnesses and the decision reduction}\label{sec:forcing-bits}
We detail the encoding issue, since an unspecified rational genericity argument would not justify witnessed hardness. For the permanent virtual branch $x=0,w=2$, powering wires have value zero or one. If $C$ is the sum of absolute input coefficients, all virtual values in the explicitly sparse evaluation, coefficient binary addition chains and selector equations can be bounded by a constant multiple of $C+1$. Hence their bit lengths are polynomial in the input length, including when exponents are encoded in binary. The physical expressions and their guards for avoiding $0,-1$ have degree at most two in the shifts. Sequential substitution of integer shifts from a grid of size exceeding twice the number of guards leaves each guard a nonzero polynomial in the remaining shifts: a nonzero degree-two polynomial in the selected coordinate over the field of remaining indeterminates has at most two roots. These polynomials can be explicitly stored with polynomially many terms and coefficient bit length. Thus the signed gate coordinates have polynomial height.

All subsequent placement choices use a bounded number of parameters per step, of bounded algebraic degree. For a finite list of $g$ nonzero polynomials of degrees at most $d$ in a fixed number of parameters, enumerating a grid with $dg+1$ values per coordinate finds a simultaneous nonzero specialization in polynomial time, by induction on the number of coordinates (or the elementary polynomial grid bound). Rational denominators are included among the guards. Independent frame placements use the nine entries of a projective matrix, copy placements the three parameters above, and the signed-to-sparse compiler uses constant-size frames, clause, hub and bridge charts. Anchor choice, dualization and the query corners likewise use bounded-depth rational formulas in boundary data. The original wire and gate frames are placed independently, intermediate copying frames are not reused, primal clauses depend only on the original signed source and anchor, the hubs depend only on core carriers and terminals, and bridges only on these hubs. Thus the coordinate-height bounds do not grow recursively with circuit depth or the number of attachment steps; already placed objects enter the exclusion tests, not the generation formulas. The constant-size grid padding is another bounded-depth formula. This gives a deterministic polynomial-time procedure for producing the rational exact drawing of the antecedent plus target. The proof is an algorithmic construction; a general-purpose implementation of the entire arithmetic-circuit compiler is not asserted.

All conclusions of the theorem now follow from the selector and the query transfer. Feasibility of one explicitly encoded quartic polynomial over $\mathbb R$ is $\exists\mathbb R$-complete~\cite[entry A1]{ETRCompendium}, so the construction proves hardness of the complement of witnessed forcing. Membership of the complement in $\exists\mathbb R$ is the existential formula for a strict drawing with nonzero target determinant. The rational supplied drawing is polynomial-time verifiable; invalid witnesses may be rejected separately. This completes the proof of Theorem~\ref{thm:witnessed}.
\end{proof}

\subsection{Field spectra and algebraic degree}\label{sec:field-spectrum}
For any extension $F\subset E$, an $F$-counterrepresentation remains a counterrepresentation over $E$, because all polynomial equalities and nonzero tests persist. Hence validity sets are downward closed in an inclusion-ordered family of fields. In general they are not identical over all Pappian fields. Fomin and Pylyavskyy~\cite{FominPylyavskyy} generate incidence theorems from tilings; Pylyavskyy and Skopenkov~\cite{PylyavskyySkopenkov} study their field dependence and counterexamples. K\"uhne and Larson~\cite{KuehneLarson} distinguish field validity from absolute incidence theorems over rings. Our contribution is the sparse, witnessed, computationally uniform encoding of validity patterns over specified fields, not field dependence itself or a classification of absolute theorems.
\begin{corollary}[Arbitrary Boolean-lattice spectra]\label{cor:spectra}
For each $k$ and any downward-closed family $\mathcal D\subseteq2^{[k]}$, there is a single nonvacuous strict real-valid incidence implication of the class in Theorem~\ref{thm:witnessed} and number fields $F_S$ forming a Boolean lattice, for which validity over $F_S$ holds exactly when $S\in\mathcal D$.
\end{corollary}
\begin{proof}
Take distinct positive primes $p_j$ and $F_S=\QQ(i,\sqrt{p_j}:j\in S)$. Their square classes are independent over $\QQ(i)$: a positive rational square in $\QQ(i)$ is already a rational square, and prime valuations prove independence. The independent sign-change automorphisms of the multiquadratic extension show that a square root of a base-field element is a multiple of a single radical monomial. Therefore $X^2+\prod_{j\in A}p_j$ has a root in $F_S$ exactly for $A\subseteq S$. Let $\mathcal M$ be the minimal sets not in $\mathcal D$. The polynomial
\[
 p(X)=\prod_{A\in\mathcal M}\left(X^2+\prod_{j\in A}p_j\right)
\]
(with empty products equal to one) has a zero in $F_S$ exactly for $S\notin\mathcal D$, and none over the reals. Apply Theorem~\ref{thm:witnessed}. Expanding the product yields at most $|\mathcal M|+1$ monomials and polynomial coefficient bit length in the explicit antichain and primes. The claim is not a size bound polynomial in $k$ alone. No separation of two real closed fields or of two algebraically closed fields of characteristic zero is implied.
\end{proof}
\begin{corollary}[Exponential number-field degree]\label{cor:fielddegree}
There are exactly-five regular, three-connected named-triple systems with the two forbidden-pattern exclusions and $O(m)$ labels that are real-representable, but for which the least degree of any number field of representation is $2^m$. There are witnessed real-valid implications of the same sparsity whose least number-field countermodel degree is $2^m$.
\end{corollary}
\begin{proof}
Use $X^{2^m}-2$ for feasibility: in the signed frontend impose the negative target constraint to select precisely the root branch, then apply Theorem~\ref{thm:hardness}. Eisenstein at two forces a degree-$2^m$ subfield in any number field of representation, and a real root field supplies a same-field drawing. For countermodels use $X^{2^m}+2$ and Theorem~\ref{thm:witnessed}, since this polynomial has no real root but is likewise Eisenstein. Binary squaring uses $O(m)$ gates and every module and copy has constant size. These are degree, not coordinate-height, bounds.
\end{proof}

For comparison we record general upper bounds that do not rely on the compiler. For a finite exact incidence specification on $N$ points and $M$ lines, normalize a nonzero homogeneous coordinate of every object, using $d=2(N+M)$ affine variables. Required incidences are equations of degree at most two; distinctness, forbidden incidences and a target noncollinearity are polynomial opens. The following statements also apply if the target is absent.
\begin{proposition}[General algebraic-degree bounds]\label{prop:degreeupper}
If such a specification with $h$ required flags has a complex representation, it has one over a number field of degree at most $2^{\min(h,d+1)}$. If it has a real representation, it has one over a real number field of degree at most $3^d$.
\end{proposition}
\begin{proof}
For the complex bound let $V$ be the zero locus of the $h$ quadratic equations in the selected coordinate chart. By affine B\'ezout, the sum of degrees of its reduced irreducible components is at most $2^h$. If $h>d+1$, generic rational linear combinations of the equations reduce their number to $d+1$ without adding zeroes: for each point off $V$, its nonzero polynomial-value vector imposes $d+1$ independent conditions on a matrix of combination coefficients. The incidence of such points and matrices has dimension less than the matrix space. A generic rational matrix lies outside its image closure. Thus the degree is also at most $2^{d+1}$. Choose a geometric irreducible component meeting the exact open and take the union of its Galois conjugates, of degree at most that of $V$. A generic rational affine slice of complementary codimension meets this union in a finite nonempty set missing the proper closed excluded locus and infinity (apply the projective dimension theorem to the component closure). A closed point of the resulting rational finite scheme has residue degree at most the slice degree. Its coordinates give the desired representation.

For the real bound we give the usual critical-point perturbation argument (cf.\ real algebraic sampling in~\cite{BPR}). Let the quadratic equations be $f_i$, and put $F=\sum_i f_i^2$. At an admissible real zero $x_*$ choose a closed ball neighbourhood inside the strict open. Over $\QQ(t)$ the map $X\mapsto X+(2t)^{-1}\nabla F(X)$ is dominant and generically finite: its Jacobian numerator has nonzero leading coefficient in $t$. Thus there are rational centres $a$ arbitrarily near $x_*$ for which the fibre is finite, since the excluded parameter locus over $\QQ(t)$ gives a proper polynomial exclusion on constant $a$. Choose $a$ so the closed ball of radius $\|a-x_*\|$ about $a$ lies in the exact open. In a real closed field of Puiseux series with positive infinitesimal $t$, minimize $F(X)+t\|X-a\|^2$. A minimum exists by coercivity for each positive real $t$ and first-order transfer. Its minimizer $y$ satisfies $\|y-a\|\le\|x_*-a\|$ and $0\le F(y)\le t\|x_*-a\|^2$. The equations $\nabla F(y)+2t(y-a)=0$ have degree at most three and a finite fibre over $\QQ(t)$. By B\'ezout the joint field $\QQ(t)(y)$ has degree at most $3^d$ over $\QQ(t)$. The bounded coordinates have real residues $b$ satisfying all equations and the exact open. Their joint residue degree is bounded by the extension degree: any residues linearly independent over $\QQ$ lift to elements linearly independent over $\QQ(t)$, by taking the least valuation of the coefficients of a purported relation and reducing. Hence $[\QQ(b):\QQ]\le3^d$. The proof gives no polynomial-height sampling algorithm. Together with Corollary~\ref{cor:fielddegree} it gives exponential-order worst-case minimum joint degree in the number of labelled objects.
\end{proof}

\section{Peeling, separators and fixed-parameter algorithms}\label{sec:fpt}
The preceding hardness results do not rule out efficient exact algorithms for structurally restricted inputs. Here named lines may have arbitrary cardinality, and throughout this section the incidence hypergraph is linear. The algorithms refer to strict realizability and ordinary bit complexity over the reals, rather than reducedness of an incidence scheme. They extend the degree-two representability baseline in~\cite{DoblerEtAl} by a parameter depending on the coupled part of an instance. Decomposition of geometric constraints is classical~\cite{FudosHoffmann,JermannSurvey}; our arguments use the complete signed point--line incidence matrix, including forbidden cross memberships.

\subsection{Canonical marked peeling}\label{sec:peel}
Let $T$ be a set of marked point labels whose coordinates are to be preserved. Call a named line $e$ removable if it contains at most one label that belongs to $T$ or has current degree at least three.
\begin{lemma}[Single-line restoration]\label{lem:peel}
Over any infinite field, deleting a removable line preserves strict realizability and the entire set of attainable positions of the marked labels. More precisely any strict drawing of the deletion extends to a strict drawing of the original system while fixing all marked points and all surviving named lines; only unmarked labels of degree at most one in the deletion may need to move.
\end{lemma}
\begin{proof}
Necessity is restriction. In the reduced drawing, at most one member of $e$ is marked or belongs to two surviving named lines; call it the rigid member if present. Work in an affine chart containing all old points (the construction and inverse recharting can equally be made projective to preserve prescribed marked positions). Choose a generic new line through that member, or a generic line without an anchor if there is none. Exclude old named lines, unintended old labels, and intersections of old named lines other than the rigid member. Require that the new line meet each old supporting line of an unmarked movable member. Distinct movable members of degree one use distinct surviving lines, because the input is linear. None of those supporting lines contains the rigid member: that would be two labels common to $e$ and an old line. Move each movable label of degree one to the intersection of its surviving line with the new line, and choose fresh positions on the new line for its isolated unmarked labels. The excluded intersections ensure all other old nonincidences and distinctions survive. There are only finitely many proper exclusions in the pencil or the plane of lines, so a choice over the original infinite field exists. The new named line and all required signed tests hold. In the projective version it is not necessary to exclude parallelism; a common recharting before and after the construction preserves original marked projective coordinates.
\end{proof}
Repeat this rule to obtain $C_T(H)$, retaining marked labels and, if desired, all other labels as isolates. This core is unique: call a family stable if every one of its lines contains at least two labels that are marked or have degree at least three \emph{within the family}. Unions of stable families are stable by monotonicity. A removable line in the current family belongs to no stable subfamily. Thus peeling deletes exactly the complement of the greatest stable family. A queue with current degrees and current counts of marked/high-degree neighbours computes the core in linear incidence time after input validation; each vertex crosses the degree threshold at most once and each incidence is updated only a constant number of times. Lemma~\ref{lem:peel} iterated gives equivalence and preserves all attainable positions of $T$. If $p_T$ is the number of retained named lines, every unmarked point on two of them is determined by a pair of lines, and distinct such points use distinct pairs. Keep these points and the marked ones, and at most two further private points per line, placing any other unmarked degree-one or isolated labels generically at the end. This yields an existence-equivalent kernel with at most $p_T$ lines and $\binom{p_T}{2}+2p_T+|T|$ point labels. The kernel need not preserve three-uniformity or regularity.

\subsection{Quadratic formulas in the line variables}\label{sec:quadratic-fpt}
For a core with $p$ lines, use a generic affine chart in which all lines are nonvertical and all labelled points finite, and write line $i$ as $y=m_i x+b_i$. A point $v$ on at least two retained lines $i,j$ has
\[
 d_v=m_i-m_j,\quad n_v=b_j-b_i,\quad x_v=n_v/d_v,\quad y_v=m_i n_v/d_v+b_i,
\]
where $d_v\ne0$. For every named line $f$ require the polynomial
\[
 G_{vf}=(m_i-m_f)n_v+(b_i-b_f)d_v
\]
to vanish if $v\in f$ and be nonzero otherwise. Also require distinct named lines, e.g. $(m_i-m_j)^2+(b_i-b_j)^2>0$ over $\mathbb R$. These are degree-at-most-two tests. Distinct multiply incident labels have different signed incidence signatures (two common lines would contradict linearity), so these tests themselves imply their distinctness. Other unmarked labels can be placed generically on their own line or in the plane. This is an existential conjunction of $O(p^3)$ tests in $2p$ variables. If a marked triple is queried, keep its three point coordinates explicitly (six additional variables), impose their exact signed incidences and pairwise distinctness, and impose the nonzero target determinant. A multiply incident unmarked point cannot equal a marked one, since its signature differs from that of any other label by linearity. Remaining unmarked points are placed as before. Thus noncollinear-target existence has a quadratic description with $2p_T+6$ variables after marked peeling. Standard singly exponential existential real feasibility algorithms~\cite{BPR} decide these systems in $2^{O(p_T\log(p_T+2))}\operatorname{poly}(N)$ bit time for encoding length $N$, and $p=p_\varnothing$ suffices for plain existence. This is a reduction to a standard exact algebraic decision subroutine, not an implementation of such a subroutine.

\subsection{Strict gluing along one or two objects}\label{sec:separators}
\begin{lemma}[One-object gluing]\label{lem:one-glue}
If two strict incidence data share precisely one labelled object (point or named line), their union is strictly realizable over an infinite field if and only if both pieces are. Any given pair of strict drawings can be combined after a generic projectivity of the second fixing the identified common object.
\end{lemma}
\begin{proof}
After identifying the shared object, use its projective stabilizer. For a point, the group is transitive on other points, lines through the point, and lines not through it. For a line, it is transitive on points of the line, points off it, and other lines. In both cases these are geometrically integral rational parameter groups; this follows directly by choosing coordinates with the common point a coordinate vector or the common line a coordinate hyperplane and writing invertible block triangular matrices. Each forbidden cross membership or coincidence is proper on the stabilizer: the only common object incidences that are forced by an orbit are those with the common point or line, already prescribed in the corresponding piece. All remaining exclusions are finite and proper. The fixed first drawing remains unchanged and a generic transformation exists over the infinite field. Restriction proves necessity.
\end{proof}
The analogous universal gluing rule holds when exactly two objects are shared and they are a point $P$ and line $L$, with their flag status the same in both pieces. In the incident case, normalize $P=(0,0,1),L:y=0$; use the invertible matrices
\[
 \begin{pmatrix}a&b&0\\0&d&0\\c&e&1\end{pmatrix},\qquad ad\ne0.
\]
The private point orbits are $L\setminus\{P\}$ and the complement of $L$, and the private line orbits are the pencil through $P$ excluding $L$ and the lines missing $P$. None is forced into a cross forbidden incidence, except prescribed incidences with the common objects. In the nonincident case take $P=(0,0,1),L:z=0$ and matrices $\operatorname{diag}(A,1)$ with $A\in\operatorname{GL}_2$; the private point orbits are $L$ and the finite points other than $P$, and the private lines fall into the same pencil/complement types. The finite-avoidance argument proves the mixed-pair gluing rule. Two shared points, or dually two shared lines, do not enjoy this universal property: take a strict rational Desargues antecedent with the three forced collinear side meets $A,B,Q$, but without their axis named. Such a drawing exists by the generic two-triangle central-projectivity construction in Section~\ref{sec:query-transfer}. A separate named line through $A,B$ with one fresh member is strictly realizable. In their union its supporting line must also contain the unlisted point $Q$, forbidden by strictness. The two pieces share only $A,B$. Dualizing gives the two-line obstruction. Thus mere graph separation by a pair of vertices of the same type does not justify independent exact feasibility solving.

\subsection{Block-parameter decision, forcing and line retention}\label{sec:block-fpt}
Decompose the positive Levi graph into vertex-biconnected blocks (bridges and isolated vertices included). The local instance of a block consists of precisely its point and line labels and its flags; a shared named line has the union of local membership lists when gluing. Its block--cut graph is a tree in each connected component. By Lemma~\ref{lem:one-glue}, the whole system is feasible iff every block instance is. The lemma handles line articulation vertices as well as point articulation vertices; in particular the two sides' private labels on a common named line can move along it. Isolated components can be placed by generic projectivities. This also shows that every linear incidence system whose Levi graph is a cactus has a strict realization over every infinite field: each cycle block is realized by generic distinct lines with no triple concurrence and its labels at consecutive intersections, and bridge blocks are trivial.

\begin{theorem}[Fixed-parameter decision and optimization]\label{thm:fpt}
Let $b$ be the largest number of named lines in any biconnected block of $C_\varnothing(H)$. Strict real realizability, maximum-weight retention of named lines with nonnegative rational weights, and minimum nonnegative line-deletion cost are solvable in $2^{O(b\log(b+2))}\operatorname{poly}(N)$ bit time. For a triple $T$, use instead the largest block line count $b_T$ of the \emph{marked} core $C_T(H)$; deciding whether a counterrepresentation to its collinearity exists, and hence universal collinearity (with the empty case understood vacuously), has the same time bound with $b_T$. The optimization bound also holds for arbitrary rational retention weights if $b$ is taken in the original, unpeeled graph.
\end{theorem}
\begin{proof}
For existence apply the preceding block factorization and Section~\ref{sec:quadratic-fpt} to each block with at most $b$ lines. For nonnegative weights let $R$ be the peeled line set. A realizable subset of the full system restricts to a realizable subset of the core; conversely every realizable subset of the core can restore all of $R$ in reverse peeling order. The relevant degrees can only be smaller than they were when the lines were originally removed. Consequently
\[
 \operatorname{OPT}(H)=\sum_{e\in R}w_e+\operatorname{OPT}(C_\varnothing(H)).
\]
To optimize on the core, for each block enumerate at most $2^b$ subsets of its line labels and test local feasibility by the quadratic formula (the block's point labels are retained). Use tree dynamic programming on the block--cut tree. A line articulation has one retain/delete bit that must agree in all incident blocks, and its weight is counted in exactly one place. A point articulation has no decision state. If the line is deleted, the adjacent pieces share no object along that cut; if it is retained, gluing is valid by Lemma~\ref{lem:one-glue}. This proves exactness, including when deleting one shared line removes obstructions in many blocks; simply summing block optima would be incorrect. Without the peeling equality the DP is valid for signed weights too. The number of blocks and rational-weight bit operations are polynomial, and the $2^b$ factor is absorbed in the bound. Minimum deletion is equivalent to maximum retention for nonnegative weights.

For a triple, first mark all three labels before peeling; unmarked peeling alone need not preserve the queried determinant. In a feasible system a triple is universally collinear precisely when a named line contains it, or the three labels lie in a common biconnected block whose instance forces it. One direction is restriction. For the converse, if there is no common block, the block--cut tree (or a separation of connected components) has a cut separating one private target from the other two, possibly sharing a target articulation. To see this, take the minimal connecting subtree of the three target positions in the block--cut tree, putting an articulation label at its articulation vertex and any other label at its block vertex. A leaf-side articulation separates a private target unless the positions already belong to a common block. For a point articulation the private target moves over the plane minus the articulation under its stabilizer, so it can avoid the fixed joining line. For a line articulation the moving point ranges along the common line or off it. The only obstructed case is when that common line contains all three targets, already covered by the first alternative. If the split is by a connected component, unrestricted projectivities suffice. These motions allow simultaneous strict cross avoidance by the same genericity proof as Lemma~\ref{lem:one-glue}. Any drawing of a block extends to the whole system, so its counterrepresentation test is complete. After checking overall feasibility, handle named-line forcing directly, answer nonforcing if no block contains the triple, and otherwise solve the quadratic noncollinearity system of the common block with at most $2b_T+6$ variables. This proves the stated bound; if the antecedent is infeasible the universal statement is vacuously true. We use $b_T$ rather than silently using the unmarked peeling parameter for a marked problem.
\end{proof}
The same mixed-point--line separator argument shows that a nontrivial forced triple cannot straddle its private sides unless all three lie on the common named line (move the side containing one private target, using the point orbit described above). We do not claim a general tree algorithm for arbitrary overlapping two-object separators. The preceding FPT bounds are independent of the hardness compiler and do not solve the bounded-degree-three or degree-four hardness question.

\section{An affine-open normal form for the entire sparse scheme}\label{sec:global}
We now strengthen the compiler from Section~\ref{sec:compiler} to a scheme morphism. Work over $A=\mathbb Z[1/2]$. Every required incidence is an equation, every nonincidence and fibrewise distinction is an open condition. In particular we retain the actual equations over nonreduced bases. The goal is a single relative affine parameter presentation of the \emph{whole} inverse image over each source patch, not merely a cover by charts with unspecified overlaps or extra branches.

\subsection{The decoder on every output and the inverse chart}\label{sec:whole-decoder}
Start with an arbitrary local-ring-valued point of the exact scheme of $B(C)$. The ring-level forcing in Section~\ref{sec:force} recovers each carrier as a regular line section, since two shared distinct ports uniquely determine its axis. The five ports of each hub are distinct labelled points, so no carrier can coincide in a residue field with a named output line containing just three labelled points. This proves that the corresponding public primal points differ from every private primal point. Duality and the exact retained rows give all the prescribed and forbidden private-point/line memberships of $J$, including those between different clause blocks. Unspecified public memberships of $J$ need not be absent: these are memberships of old points in unnamed carriers. The marker and scaffold argument in Section~\ref{sec:force} gives the original-label distinctions over every residue field and hence the required diagonal opens over a local ring. Positive source determinants vanish in the ring itself; negative determinants are units. All constructions are functorial under base change, giving a canonical morphism $\pi_C:X_{B(C)}\to S_C$ on the entire exact output.

The remaining task is to coordinate all its relative parameters uniformly. Choose an open $V\subset S_C$ with normalized primitive lifts of all original points and a standard complement $e_j$ such that $M=[x_1,x_2,e_j]$ is invertible; choose such complements also for the first two boundary points of each positive clause. Finitely many such choices cover the source. The anchor avoids every original pair join by the marker argument, so over this whole patch it is uniquely
\[
 a=M(\rho,\sigma,1)^\mathsf T.
\]
This supplies two affine parameters. For the dual carrier of the anchor the vector $c_a=M^{-\mathsf T}e_3$ has $a^\mathsf T c_a=1$. For each original label $x_i$ choose $c_i$ from its unit coordinate, with $x_i^\mathsf T c_i=1$. These are regular off-carrier reference vectors, including for the moving anchor.

A negative boundary matrix $[x,y,z]$ is invertible, including for the scaffold. For a positive clause, if $z=cx+dy$ in primitive lifts then $c,d$ are units by the boundary distinctions; normalize with the frame matrix $[cx,dy,e_j]$. These choices depend only on the source and anchor, not on the private realization. Apply the complete clause charts of Section~\ref{sec:relative}. Their formulas give primitive lifts of all private primal points, and the joins of the indicated private endpoints give primitive lifts of their named lines. The marker joins likewise give primitive lifts. Dualize these covectors to obtain canonical terminal lifts for the core points. No new equation is needed for a public membership other than the prescribed one; in particular the additional opposite-ray example is allowed whenever it survives the output exactness opens.

For each hub root $p$ on the carrier $z$, choose once and for all a different terminal $p'$ of that carrier. The matrix $[p,p',c_z]$ is invertible throughout the exact output, sends the line at infinity to the carrier, and sends the first coordinate point to the root. This is a normalization from data already constructed. Apply the entire rooted hub chart and thereby obtain fixed vector formulas for the relay ports. For a bridge with four ordered lifts $q_0,q_1,q_2,q_3$, set $N_0=[q_0,q_1,c_z]$ and write $N_0^{-1}q_2=(a_2,b_2,0)^\mathsf T$. Distinctions give units $a_2,b_2$, so $N=[a_2q_0,b_2q_1,c_z]$ sends the first three standard directions to the three boundary points. Write $N^{-1}q_3=(c_3,d_3,0)^\mathsf T$. The elements $c_3,d_3,d_3-c_3$ are units and the fourth direction has modulus $\lambda=d_3/c_3$. Now apply the complete bridge chart. All cyclic closing bridges are treated in the same way: their ports have already been constructed and no cross-ratio equation remains.

Use in order the two anchor parameters, two per negative clause, six per positive clause, seven per rooted hub and seven per bridge. Their total is
\[
 D=2+2q_-+6q_++14R.
\]
On $V\times\AffineSpace^D_A$ impose the unit conditions and primitivity of projective vector formulas at every construction step, followed by all output distinctions and forbidden memberships. These are open conditions, and the equations are already identities. This defines $\Omega_V$. Conversely every output over $V$ recovers its original labels and anchor, then all clause parameters, then the hubs using the fixed matrices, and finally all bridge parameters. Every denominator used is a unit in that output; the formulas are the exact inverses proved in Section~\ref{sec:relative}. Thus both compositions agree over arbitrary local coefficient rings, including rings with nilpotents. They commute with restriction and base change and give
\[
 X_{B(C)}\times_{S_C} V\simeq\Omega_V.
\]
In particular no extra component is omitted by a private-frame choice or by restricting the centre to lie off the carrier. The extension proof of Section~\ref{sec:extension} gives a nonempty fibre at every geometric source point. An algebraic closure of any residue field is infinite, so this also proves scheme-surjectivity. Projection from an open of a product with affine $D$-space is smooth of pure relative dimension $D$; its nonempty residue-field fibres are geometrically integral and rational. Same-field extensions over infinite fields follow from the same proof (not from the assertion of surjectivity alone). This proves Theorem~\ref{thm:sparsify}.

\subsection{Algebraic and topological consequences}\label{sec:fibres}
\begin{proposition}[Component and singularity transfer]\label{prop:component}
After any noetherian base change $T\to S_C$, inverse image under the sparse decoder gives bijections of algebraic irreducible components and connected components and preserves nonempty finite component intersections and their irreducible-component structure. Corresponding reduced integral components have function fields related by a purely transcendental extension of degree $D$. At compatible rational points over a field $k$, the unframed completed local rings satisfy
\[
 \widehat{\mathcal O}_{X,x}\simeq\widehat{\mathcal O}_{S,s}[[t_1,\ldots,t_D]].
\]
For noetherian schemes the nilradical is pulled back from the source. In particular the reducedness and singularity statements concern actual schemes. Over $\mathbb C$ the decoder induces a bijection of analytic path components and a surjection of fundamental groups (with compatible base points).
\end{proposition}
\begin{proof}
A smooth surjection is open. An open surjection with irreducible fibres has irreducible inverse image over an irreducible base: two nonempty opens have intersecting open images, and their nonempty intersections with one common fibre meet. Apply this to each irreducible component of a noetherian base. Surjectivity and maximality show that their inverse images are exactly the irreducible components of the total space. Intersections commute with inverse image, so the same argument after base change to an intersection proves the assertions about intersections. A clopen partition of the total space cannot split a connected fibre; its two images would partition the base into disjoint opens. The component correspondence follows since connected components of a noetherian scheme are open and closed. The affine-open presentation over the generic point gives the function field formula; at field-rational lifts the product chart gives the completed-local-ring formula. A smooth scheme over a reduced base is reduced, and the pullback of the nilradical of the noetherian source is nilpotent, so it equals the nilradical of the output. For the complex assertion, each nonempty Zariski open of affine complex space is path connected. The product charts give local analytic sections; subdivide a base path into intervals admitting such lifts and join successive lifts within their common fibres. The same construction on a loop, closing the lift inside the final fibre, gives surjectivity on fundamental groups. No homotopy equivalence or injectivity on fundamental groups is implied.
\end{proof}

\begin{example}[Real components need not be preserved]\label{ex:real-components}
Let $C_m$ consist of $m\ge2$ indexed copies of $\operatorname{NCOL}(x,y,z)$. All these signed source schemes have the same connected real space, the orbit of an ordered noncollinear triple under $\PGL_3(\mathbb R)$. That group is connected (normalize determinant to one by its real cube root, and use polar decomposition). In every real output, the first negative clause supplies an ordered private projective frame, and it can be normalized to its standard sign frame. This makes the public boundary the coordinate triple. The other negative clauses have parameters $(b_j,c_j)\in(\mathbb R^\times)^2$ in the negative chart. Their signs are continuous invariants on the whole output because the first-frame normalization is globally defined. Explicitly, with $[PQR]=\det(P,Q,R)$ and $A_j$ the first private point of clause $j$, these invariants are the signs of the globally defined units
\[
 \frac{[xA_jz][A_1yz]}{[A_jyz][xA_1z]},\qquad
 \frac{[xyA_j][A_1yz]}{[A_jyz][xyA_1]}.
\]
The ratios equal $b_j/b_1,c_j/c_1$ in the coordinate frame. Every sign vector occurs: choose the successive negative frames in the desired orthants, avoiding the finite proper exclusion loci of the attachment proof. No nonzero real polynomial vanishes on a nonempty open orthant. Complete the scaffold and carrier rings while keeping these choices fixed. Thus the real output has at least $4^{m-1}$ connected components. This does not contradict its geometric integrality and rationality as an algebraic scheme. The example also rules out an assertion of arbitrary real homotopy preservation by this decoder.
\end{example}

\subsection{Global affine universality at maximum degree five}\label{sec:univ}
We use the classical scheme-universality input of Cartwright~\cite[Theorem~5.3]{Cartwright}. For a finite-type $\mathbb Z$-algebra it produces a simple rank-three matroid with normalized realization scheme an open in an affine-space product over the target, surjecting onto it. The construction has a fixed ordered projective frame: one can use the two non-common reference labels on each of two distinct reference lines in its normalization. Releasing that frame adds the $\PGL_3$ factor. Recording all dependent triples as positive clauses and basis triples as negative clauses gives the full unframed signed scheme, not merely its field-valued solutions: for a simple rank-three matroid every pair extends to a basis, so point injection follows on this open. The normalized source is smooth over the given target with nonempty geometrically integral rational fibres, and releasing the frame preserves those properties. A finite-type $A$-algebra is a finite-type $\mathbb Z$-algebra, so apply this theorem to it and base change to $A$; for an affine finite-type $\QQ$-scheme spread out the finitely many defining coefficients and then base change to $\QQ$. Composing with Theorem~\ref{thm:sparsify} gives the whole-output smooth surjection and the component transfer in Corollary~\ref{cor:universality}. The composed fibres are geometrically integral by openness and irreducibility of the successive fibres. They are rational because the first fibre is rational, and the second has purely transcendental function field over its generic point. The empty target can be obtained from contradictory signed clauses. This is a sparsity refinement of classical universality, not an unrestricted universality claim. It does not assert preservation of an entire realization space by homeomorphism, or global universality for nonaffine targets by patching independent affine constructions.

\section{Smooth regularization and the universality threshold}\label{sec:smooth-padding}
The nine-layer regularization proves feasibility preservation. It does not follow that its actual completed realization scheme has the affine-open structure of Theorem~\ref{thm:sparsify}. For instance, consider a singular geometric realization of the uncompleted system and its common-translation lifts. On a common affine chart, let $w_p$ be any tangent motion of its points. Assign to the point $p$ in layer $(i,j)$ the infinitesimal displacement $s_iw_p$, with $s_0=0$, $s_1\ne0$. Within each layer this is a scalar multiple of the same infinitesimal incidence motion. Along a row connector its displacement is affine-linear in $s_i$, and along a column it is constant, so every connector remains collinear to first order. These extra directions fix layer zero but project onto every tangent direction of a layer with $s_i\ne0$. If the restriction to layer zero were smooth at this common-translation lift, its fibre would be smooth, yet the restriction from that fibre to the singular layer would have surjective tangent map. Such a tangent-surjective morphism from a smooth local scheme to a singular finite-type scheme over an algebraically closed field is impossible: choose minimal formal coordinates of the target, whose images have independent linear parts, and extend these to formal coordinates of the smooth source. The induced map from the corresponding power-series ring is injective, forcing the target ideal of relations to be zero. This obstruction applies at common-translation lifts, not to all possible completion constructions. We use a different construction for a smooth decoder.

\subsection{Two rational smooth bodies for exact degree five}\label{sec:cap-bodies}
We need two fixed named triple systems $H_r$ for $r=3,4$, with $r$ distinguished degree-four port labels and every other label of degree five. Their ports must form a projective frame in the sense of an ordered noncollinear triple ($r=3$) or an ordered four-point frame ($r=4$). Both bodies must be exact, have Levi connectivity three, and omit $P_8,D_{10}$. Moreover each must have a rational smooth point of its actual incidence scheme. We give literal certificates using points on the cubic $P(t)=(t,t^3,1)$; any three distinct parameters with sum zero yield collinearity, since the determinant factors, up to sign, into the Vandermonde product and the sum. No line can contain a fourth such label, since the polynomial induced by a nonzero line covector has degree at most three and cannot be identically zero.

For $H_3$ take the integers from $-19$ to $20$, omitting $19$, and the port parameters $-4,1,8$. For $H_4$ take all integers from $-20$ to $20$, and the ports $-9,-3,5,7$. The named triples are the lists in Table~\ref{tab:bodies}; all other collinearities are unnamed and allowed. These are two explicit fixed-body witnesses. The degree counts are $5n-r=3m$ with $(n,m)=(39,64),(41,67)$.

\begin{table}[htbp]
\centering\footnotesize
\begin{tabular}{@{}p{.47\textwidth}p{.47\textwidth}@{}}\toprule
$H_3$ ($39$ points, $64$ rows)&$H_4$ ($41$ points, $67$ rows)\\\midrule
 $(-19,-1,20)\;\;(-19,2,17)$ & $(-20,0,20)\;\;(-20,2,18)$\\
 $(-19,3,16)\;\;(-19,6,13)$ & $(-20,3,17)\;\;(-20,5,15)$\\
 $(-19,9,10)\;\;(-18,-2,20)$ & $(-20,8,12)\;\;(-19,0,19)$\\
 $(-18,2,16)\;\;(-18,4,14)$ & $(-19,1,18)\;\;(-19,2,17)$\\
 $(-18,5,13)\;\;(-18,7,11)$ & $(-19,5,14)\;\;(-19,9,10)$\\
 $(-17,-1,18)\;\;(-17,0,17)$ & $(-18,-2,20)\;\;(-18,2,16)$\\
 $(-17,5,12)\;\;(-17,7,10)$ & $(-18,4,14)\;\;(-18,5,13)$\\
 $(-17,8,9)\;\;(-16,-4,20)$ & $(-18,8,10)\;\;(-17,-2,19)$\\
 $(-16,1,15)\;\;(-16,2,14)$ & $(-17,3,14)\;\;(-17,4,13)$\\
 $(-16,3,13)\;\;(-16,5,11)$ & $(-17,6,11)\;\;(-17,8,9)$\\
 $(-15,-1,16)\;\;(-15,0,15)$ & $(-16,-4,20)\;\;(-16,1,15)$\\
 $(-15,4,11)\;\;(-15,6,9)$ & $(-16,3,13)\;\;(-16,6,10)$\\
 $(-15,7,8)\;\;(-14,-6,20)$ & $(-16,7,9)\;\;(-15,-4,19)$\\
 $(-14,-4,18)\;\;(-14,-3,17)$ & $(-15,-1,16)\;\;(-15,3,12)$\\
 $(-14,2,12)\;\;(-14,6,8)$ & $(-15,5,10)\;\;(-15,6,9)$\\
 $(-13,-5,18)\;\;(-13,-2,15)$ & $(-14,-6,20)\;\;(-14,-4,18)$\\
 $(-13,1,12)\;\;(-13,3,10)$ & $(-14,-3,17)\;\;(-14,-2,16)$\\
 $(-13,5,8)\;\;(-12,-8,20)$ & $(-14,2,12)\;\;(-13,-5,18)$\\
 $(-12,-5,17)\;\;(-12,-4,16)$ & $(-13,-4,17)\;\;(-13,0,13)$\\
 $(-12,-2,14)\;\;(-12,0,12)$ & $(-13,1,12)\;\;(-13,6,7)$\\
 $(-11,-7,18)\;\;(-11,-4,15)$ & $(-12,-7,19)\;\;(-12,-5,17)$\\
 $(-11,-3,14)\;\;(-11,-2,13)$ & $(-12,-3,15)\;\;(-12,0,12)$\\
 $(-11,4,7)\;\;(-10,-8,18)$ & $(-12,1,11)\;\;(-11,-9,20)$\\
 $(-10,-5,15)\;\;(-10,0,10)$ & $(-11,-8,19)\;\;(-11,-5,16)$\\
 $(-10,1,9)\;\;(-10,3,7)$ & $(-11,-3,14)\;\;(-11,0,11)$\\
 $(-9,-8,17)\;\;(-9,-7,16)$ & $(-10,-8,18)\;\;(-10,-5,15)$\\
 $(-9,-3,12)\;\;(-9,-2,11)$ & $(-10,-1,11)\;\;(-10,3,7)$\\
 $(-9,3,6)\;\;(-8,-6,14)$ & $(-10,4,6)\;\;(-9,-7,16)$\\
 $(-8,-1,9)\;\;(-7,-6,13)$ & $(-9,-4,13)\;\;(-9,-1,10)$\\
 $(-7,-3,10)\;\;(-7,2,5)$ & $(-8,-7,15)\;\;(-8,-6,14)$\\
 $(-6,-5,11)\;\;(-6,0,6)$ & $(-8,-3,11)\;\;(-7,-2,9)$\\
 $(-5,1,4)\;\;(-3,-1,4)$ & $(-7,-1,8)\;\;(-6,-2,8)$\\
 & $(-6,-1,7)\;\;(-6,2,4)$\\
 & $(-5,1,4)$\\
\bottomrule\end{tabular}
\caption{The two cap bodies, listed by their integer parameter triples. Each triple sums to zero. The names of the ports are the parameters specified in the text.}\label{tab:bodies}
\end{table}

The full-rank certificate is in ordinary affine coordinates (two per labelled point). The Jacobian of each determinant equation has, at one of its points, the first two components of the cross product of the other two points, with cyclic signs. The columns are indexed $0,1,\ldots,2n-1$, using increasing parameter order and the two affine coordinates in turn. The indicated square minors modulo $p=1000000007$ have determinants
\begin{center}
\begin{tabular}{lrrr}\toprule
Body&Rank minor&Determinant mod $p$&Levi deletions of size $\le2$\\\midrule
$H_3$&64&358201050&5357\\
$H_4$&67&73379550&5887\\\bottomrule
\end{tabular}
\end{center}
The minor column lists are specified in the accompanying literal data and can also be obtained by taking pivot columns in left-to-right row reduction modulo $p$. Thus these are certificates of full row rank over $\QQ$, proving smoothness at the displayed rational point by the Jacobian criterion for the actual determinant equations. The degree ledger, all point and line distinctions, the $2496$ and $2747$ named incidence evaluations, frame determinants, every Levi deletion of size at most two, and absence of injective named copies of either pattern are checked by exact arithmetic. The pattern test uses the row-assignment search of Section~\ref{sec:structure} with the full row set and no boundary restriction. Both patterns themselves are positive controls. These tests can be reproduced from the literal tables by \texttt{check\_caps.py}; no numerical rank or search assumption is used for existence. The body tables here are newly constructed witnesses for the smooth-completion argument.

\subsection{Smooth caps on three or four distinct old roots}\label{sec:cap-gluing}
Over $\QQ$, take in the smooth frame-port locus of $X_{H_r}$ the geometrically integral component containing its rational witness, denoted $Y_r$. Such a component is an open subscheme: over an algebraic closure smooth schemes over a field have disjoint open-and-closed irreducible components, and the unique component through a rational point is Galois invariant and descends. The action of the connected group $\PGL_3$ preserves it. Evaluation at the ordered port tuple is locally a product over the homogeneous configuration space of ordered noncollinear triples or projective frames. Indeed on unit-coordinate charts choose projective transformations taking the standard port tuple to the variable one. For three points use their normalized lifts as a basis; for four also rescale using the fourth point. The resulting fixed-frame fibre times the patch is the whole inverse image, by the group action and its inverse. Thus this port evaluation is smooth, surjective, and has geometrically integral fibres. For each allowed field the orbit of the rational witness supplies a point in every frame fibre. Fibre rationality of $Y_r$ is not assumed.

Given $r$ distinct old point labels $p_i$, attach two fresh bodies with ports $a_i,b_i$ and add the $r$ rows $\{p_i,a_i,b_i\}$. Each new label has degree five and each root gains one incidence. We prove that these caps can be attached to \emph{every} old exact drawing over an infinite characteristic-zero field, even when its roots are collinear or lie on old named lines. This is an all-input finite-avoidance assertion, not merely a generic-root construction.

Choose a ray $L_i$ through each $p_i$ and distinct new port positions $a_i,b_i$ on it, away from $p_i$. Require distinct rays, no three concurrent, and both port tuples frames. This is a nonempty open of an iterated projective-bundle space. Rays through distinct fixed points can be chosen without triple concurrency; generic points on them form the two frames. Each body is a projective image of its rational template. Its frame positions determine its placement up to the diagonal stabilizer in the three-port case, and determine it uniquely in the four-port case. The parameter space of admissible pairs of projectivities is geometrically integral and rational, by these frame coordinates. Each individual body projectivity can range through a dense open of $\PGL_3$: first choose it generically, then choose the other port positions on the resulting rays. Thus all unwanted incidences with old points and lines are proper exclusions, as are the events that a link ray contains an unintended point of its own body (the join of a port and another body point varies with that body's projectivity). Choose rays missing every unintended old point.

For cross-body exclusions fix one body, say $B$, in a generic position with its named lines missing every old root. Then $L_i=p_i\vee b_i$. Allowed matrices $G$ for body $A$ satisfy the linear constraints $L_iGq_i=0$ on its fixed template port vectors $q_i$. The invertible locus is nonempty since generic targets on the rays form a frame. For $r=3$, take the first three template ports as coordinate vectors. The three columns of $G$ vary independently in the planes $\ker L_i$. If a nonport $q$ has at least two nonzero coefficients, the span of its possible images is all of $K^3$, because the corresponding planes are distinct. For a port the image spans the required ray. For $r=4$ use $q_4=q_1+q_2+q_3$ in the template basis. The columns $v_i$ satisfy $L_iv_i=0$ and $L_4(v_1+v_2+v_3)=0$. If a nonzero covector $f$ annihilates all images of $q=(a,b,c)$, linear duality gives
\[
 af=\lambda_1 L_1+\lambda_4L_4,\quad
 bf=\lambda_2 L_2+\lambda_4L_4,\quad
 cf=\lambda_3 L_3+\lambda_4L_4.
\]
If $\lambda_4=0$ at most one of $a,b,c$ is nonzero, by distinctness of the rays; this is a port. Otherwise no coefficient can vanish, and the no-three-concurrent condition implies that the intersection of the three planes $\operatorname{span}(L_i,L_4)$ is the line spanned by $L_4$. Hence all $\lambda_i=0$ for $i=1,2,3$ and $a=b=c$, giving the fourth port. Thus nonport images again range densely in the projective plane; each port can move densely on its own ray by the free choice of frame positions. Passing to the invertible open of the matrix space does not change these density conclusions.

Consequently each point of $A$ can avoid every named line and every labelled point of $B$. For a port this uses the fact that its ray contains an old root and therefore is not a named line of the fixed body $B$. Interchange the roles of the bodies to prove the other forbidden memberships are proper. A cross-body named-line equality would imply an unwanted membership. Other link-ray exclusions are covered by the old-point and own-body arguments; the same arguments with the bodies interchanged avoid unintended ports and points on the links. All bad events are proper closed conditions on the same integral parameter space, so their finite union has nonempty complement over the infinite ground field. We obtain an exact cap keeping every old object fixed, with the body projectivities lying in $Y_r$.

At scheme level, over an arbitrary old exact scheme first choose rays through its roots and the two port positions on each. This is an open of a smooth tower of projective bundles, with geometrically integral fibres. Pull back the two evaluation maps $Y_r$ along the port tuples, then impose mixed exactness opens. Over local rings the line variables are unique joins, so this is precisely the specified open of the actual cap realization scheme, including nonreduced families. Smoothness and geometric integrality of fibres follow from those of the successive maps and the open-surjection argument of Proposition~\ref{prop:component}; nonemptiness of every geometric fibre and same-field lifting follow from the preceding placement proof. The proof needs no smoothness of the old scheme.

\subsection{Global degree-five smooth completion}\label{sec:smooth-five}
Let the old system have degrees in $\{3,4,5\}$, at least three degree-three points, and the desired three-connectivity and named-pattern exclusions. Its degree deficit is $\Delta=5N-3M\ge6$. List each vertex once or twice according to its deficit, keeping repeated entries consecutive. Put $k=\lfloor\Delta/3\rfloor\ge2$ and distribute the list cyclically among $k$ groups. Each group has size three or four, with distinct roots (two consecutive entries go to different groups). Attach one cap to each group. If $a,b$ count the groups of size three and four respectively, the new sizes are
\[
 3a+4b=\Delta,\quad N'=N+78a+82b,\quad M'=M+131a+138b.
\]
Every point now has degree exactly five. Linearity holds because each link has only one label in any constituent piece. No new linking row belongs to a Berge triangle: a pair of ordinary rows in different pieces cannot intersect, two links of one group are disjoint, and links of different groups can meet only at an old root and cannot meet a common ordinary row in distinct other points. Three links meeting pairwise can only meet at the same old root. Since the patterns are connected and triangle-covered they lie in old or body pieces, where they are excluded. After two global Levi deletions each old/body piece remains connected, and each cap has an intact link among its three or four vertex-disjoint links (including their row vertices), connecting both bodies to the old graph. Every other surviving link-row vertex has at least one surviving point neighbour. Thus three-connectivity survives. Restriction of the whole completed output to the old labels is a morphism, with a same-field lift for each old drawing; the specified open using $Y_r$ in each body maps smoothly and surjectively with geometrically integral fibres. There is no assertion of smoothness or rational fibres of the whole completed scheme. Applying this to $B(C)$ and then to the classical source in Section~\ref{sec:univ} proves the exact-degree-five assertion of Corollary~\ref{cor:universality}, including local singularity universality. All claims about these smooth caps are restricted to characteristic zero; we do not need a positive-characteristic full-rank theorem for the new bodies.

\subsection{Maximum versus exact degree four}\label{sec:smooth-four}
For comparison we record a smaller regularization which works for the entire exact scheme over $\mathbb Z$, but does not preserve three-connectivity. A rooted body $H$ has eight cube labels $A,B,C,D,E,F,G,T$ (lexicographic order of binary triples), the three direction labels $I_0,I_1,I_2$, a centre $O$, and a root $h$. Take every cube edge of direction $j$ with $I_j$ as third point, except the two triples $AEI_0,BDI_1$. Include the four opposite-corner triples $ATO,BGO,CFO,DEO$ and $hAD,hBE,hI_0I_1$. All labels have degree four except $h$, which has degree three. The literal table has 13 points and 17 rows, and omits the two named patterns by exhaustive row assignment.

The row $hI_0I_1$ excludes $I_2$ and all corners. The named $I_2$ edge through each corner excludes $I_0,I_1$, forcing both its affine coordinates to be units. Thus $(I_0,I_1,I_2,A)$ is a projective frame in every exact realization; normalize it to $(e_1,e_2,e_3,(1,1,1))$. The retained cube edges give the complete affine chart before the four opposite-corner and root equations:
\[
\begin{array}{llll}
 A=(1,1),&B=(b,b),&C=(1,c),&D=(d,cd),\\
 E=(g,b/d),&F=(dg,b),&G=(g,c),&T=(dg,cd),
\end{array}
\]
with $b,c,d,g$ units. These formulas simply use equal horizontal/vertical coordinates for the first two edge directions and equal coordinate ratio for the third; they are unit eliminations. The point $O$ is the meet of $AT$ and $BG$. The remaining $CF$ incidence has equation $-(b-c)(b-d)(c-g)(dg-1)=0$ up to a unit. Here $b-c,c-g,dg-1$ are units by the exclusions of $B$ from $CGI_0$, $G$ from $ABI_2$, and $F$ from $ACI_1$. Thus $b=d$ in the actual ring, and the fourth concurrence $DEO$ is then an identity. The root on infinity gives the parallel-direction equation
\[
 (1-cd)(g-d)=(d-1)^2.
\]
Since $D\ne C$, $d-1$ is a unit, so solve $g=d+(d-1)^2/(1-cd)$. The recovered vectors are $O=[d(g+1):d(c+1):d+1]$ and $h=[d-1:cd-1:0]$. The remaining conditions are exactly opens in the parameters $c,d$. This gives a scheme isomorphism of the whole $X_H$ with $\PGL_3$ times an open of $\AffineSpace^2_{\mathbb Z}$, not just a rational parametrization of a selected branch. Nonemptiness in every infinite characteristic follows by clearing the unit denominator $1-cd$: all 51 required memberships are polynomial identities and each of the 384 exclusion events (78 point pairs, 136 line pairs, 170 forbidden memberships) has integer coefficient gcd one across its polynomial components. These identities, the two eliminations and the pattern exclusions are independently checked by \texttt{check\_four\_padding.py}. For every prime at least one polynomial component of each event survives; a finite union of their zero sets cannot cover the parameter plane over an infinite field. A rational example is $c=-1,d=2,g=7/3$.

For a fixed root, $h$ has first coordinate a unit in the normalized frame, so the matrix with columns $h,I_1,I_2$ moves the reference root to $h$. The rooted fibre is a product of the shape open and a projective-point stabilizer of dimension six. Hence the rooted scheme is smooth with geometrically integral rational fibres of dimension eight over the root coordinate. To fill one missing unit of degree at an old point $p$, take two copies of $H$ with roots $h_1,h_2$ and add the triple $ph_1h_2$. Its fixed-$p$ scheme is an open in the tower choosing the join line through $p$ (one parameter), distinct $h_1,h_2$ on it (two), and the two rooted bodies (eight each). To show nonemptiness, choose the line avoiding other old points and attach the bodies by projectivities fixing their roots. Such a stabilizer moves every other point densely in the complement of the root, every line through the root densely in its pencil, and every line not through the root densely in the complement of that pencil. Each mixed exclusion is proper; protect the joining line as well. The fixed-root fibre is therefore a nonempty open of a smooth rational geometrically integral parameter scheme of dimension 19. The restriction is smooth and surjective over $\mathbb Z$, including on nonreduced bases. Attach one such filler at each missing degree unit of an old maximum-four system. This makes every degree four, adding $26\Delta$ points and $35\Delta$ rows with $\Delta=4N-3M$, and the whole restriction has geometrically integral rational fibres of relative dimension $19\Delta$. The linking row cannot belong to a Berge triangle and the bodies have no forbidden patterns, so named-pattern exclusion survives. There are cut vertices; we explicitly make no three-connectivity claim. Thus maximum and exact degree four are equivalent for the possibility of actual singularity universality in the named model without additional connectivity restrictions. Neither version of degree-four universality follows from this padding.

\section{The subcubic boundary: constructive charts}\label{sec:subcubic}
We now turn from sparse feasibility and universality to the structural lower-degree problem. Work in characteristic zero except for the closing-flag lemma, which works over every field.
\paragraph{Why a degree threshold is plausible.}
In the flag model each labelled point and line has two degrees of freedom. A flag contributes one equation, but counting these equations alone does not distinguish redundancy from a higher-order obstruction. At a point with two distinct incident lines, their two local equations have independent normal directions. At a point with three incident lines, there can be a dependency, and in a closed cubic system this dependency propagates through both sides of the Levi graph. In contrast, at degree four a point can participate in an additional constraint without using up every degree of freedom of a neighbouring construction. Our upper bound exploits precisely this capacity: it connects several genuinely doubled blocks through ordinary incidences, with the relative projectivities supplying the degrees of freedom needed for the new equations. The proof below makes these observations at the level of schemes.

\begin{lemma}[Closing-flag chart]\label{lem:flag}
A nonempty exact source for a 2-degenerate partial Levi graph is smooth, geometrically integral and rational over $k$. For a connected cubic Levi graph on $2n$ vertices the exact scheme is either smooth or a hypersurface in such a smooth source of dimension $n+1$.
\end{lemma}
\begin{proof}
Reverse a degeneracy order. A vertex with zero earlier neighbours is free in $\PP^2$; one neighbour gives a projective-line bundle; two neighbours determine a join or meet, with a unit minor by distinctness. These are actual mutually inverse constructions locally, and the additional exclusions are opens. The resulting nonempty source is smooth and rational, of dimension twice the number of vertices minus the number of required flags. A proper induced subgraph of a connected cubic graph cannot contain a nonempty 3-core: retaining degree three forces retention of every neighbour. The same argument shows a connected noncubic subcubic graph is 2-degenerate. In a cubic graph deleting any one flag destroys the 3-core. Keep the deleted flag neutral and restore it as one section on the smooth integral relaxed source, whose dimension is $4n-(3n-1)=n+1$. The section is either identically zero or locally a nonzerodivisor. This proves the assertions, including the local complete-intersection property. All statements persist on further exact opens.
\end{proof}

\section{Cycles control nilpotence}\label{sec:lower}
\paragraph{Stresses and circulations.}
At a geometric realization choose homogeneous lifts $p,\ell$. A dependence among the rows of the incidence Jacobian is a stress $(w_{p\ell})$ with
\begin{equation}\label{eq:stress}
\sum_{\ell\sim p}w_{p\ell}\ell=0,\qquad
\sum_{p\sim\ell}w_{p\ell}p=0.
\end{equation}
At a cubic vertex the three neighbour vectors span a plane and any two are independent; their relation is unique up to scale and has no zero entry. Thus in a connected cubic graph a nonzero stress is unique up to scale and has full support. A zero coefficient would propagate along every edge. A point without stress is smooth by the Jacobian criterion.

At a stressed realization $x$, orient all edges from points to lines. A tangent vector $(\dot p,\dot\ell)$ gives edge values
\begin{equation}\label{eq:flow}
c_{p\ell}=w_{p\ell}\ell(\dot p)=-w_{p\ell}\dot\ell(p).
\end{equation}
They do not depend on the lifts of the tangent vectors modulo the radial direction. By~\eqref{eq:stress}, $c$ is a circulation. Conversely, at a point the map from its two-dimensional projective tangent space to the three incident edge values is injective, since the three covectors span its annihilator; its image is the sum-zero plane. The dual assertion holds at a line. Thus conservation reconstructs all velocities uniquely, and agreement on each edge gives the linearized flags. We obtain $T_xX_H\cong Z_1(G;k)$, of dimension $3n-2n+1=n+1$. Induced-cycle circulations span this space: split any simple cycle along a chord, inductively. A cycle circulation is supported on the vertices of that cycle, and is nonzero on each of its edges.

\begin{figure}[htbp]
\centering
\begin{tikzpicture}[x=1cm,y=1cm,>=Stealth,font=\small]
\begin{scope}
\foreach \i in {0,...,5}{\coordinate (v\i) at ({1.13*cos(90-60*\i)},{1.13*sin(90-60*\i)});}
\foreach \i in {0,...,5}{\pgfmathtruncatemacro{\j}{mod(\i+1,6)}\draw[very thick,blue!65!black,->] (v\i)--(v\j);\draw[gray,densely dashed] (v\i)--({1.58*cos(90-60*\i)},{1.58*sin(90-60*\i)});}
\foreach \i in {0,2,4}{\filldraw[fill=white,draw=black] (v\i) circle (2.8pt);}
\foreach \i in {1,3,5}{\filldraw[fill=white,draw=black] ($(v\i)+(-.075,-.075)$) rectangle ($(v\i)+(.075,.075)$);}
\node at (0,0) {$\Gamma$};
\node[align=center,font=\footnotesize] at (0,-1.85) {induced Levi cycle\\outside rates zero};
\end{scope}
\begin{scope}[shift={(4.05,0)}]
\draw[gray,thick] (-1.15,-1.13)--(-1.15,1.25) node[above,black] {$L_i$};
\draw[gray,thick] (1.15,-1.13)--(1.15,1.25) node[above,black] {$L_{i+1}$};
\coordinate (p) at (-1.15,-.42);\coordinate (q) at (0,.06);\coordinate (r) at (1.15,.54);
\draw[blue!65!black,thick] (-1.43,-.537)--(1.43,.657);
\fill (p) circle(2pt) node[left] {$P_i$};\fill (q) circle(2pt) node[above] {$Q_i$};\fill (r) circle(2pt) node[right] {$P_{i+1}$};
\node[blue!65!black] at (.63,-.17) {$R_i$};
\node[align=center,font=\footnotesize] at (0,-1.85) {central projection through $Q_i$\\between the two carriers};
\end{scope}
\end{tikzpicture}
\caption{Left: a schematic cycle circulation; circles and squares represent points and lines, respectively. The arrows indicate the circulation direction (not the fixed orientation of the flags). Right: the geometric step corresponding to a row on the cycle. Repeating it gives a projective return on the initial carrier.}\label{fig:cycle}
\end{figure}
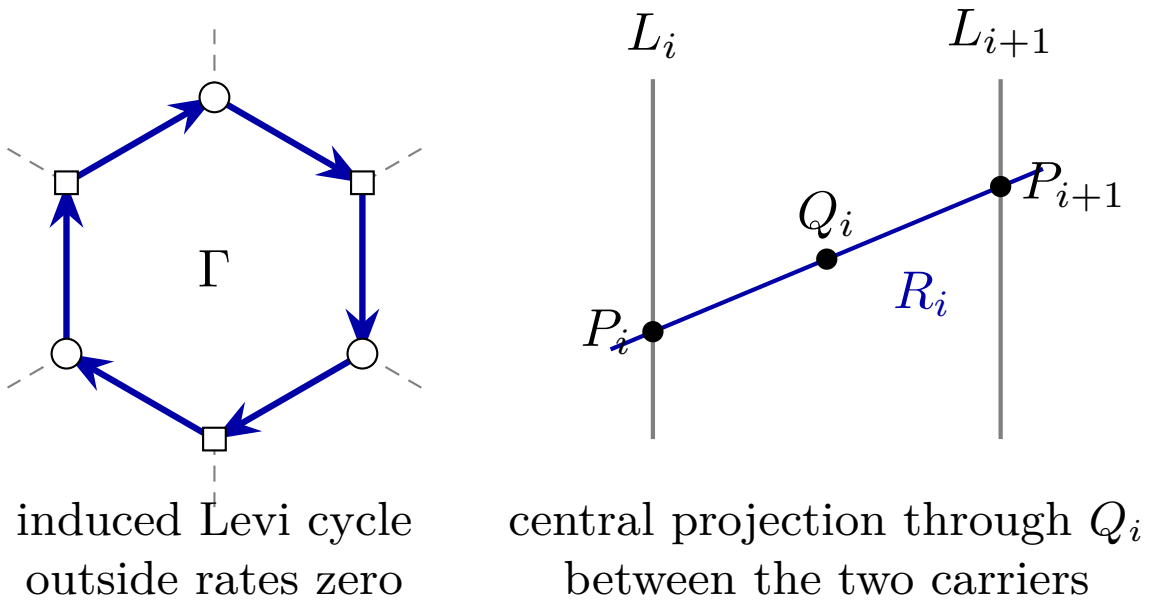

The correspondence is useful for more than a dimension count. At a point $p$, the numbers $w_{p\ell}\ell(\dot p)$ are signed rates of displacement normal to the three incident lines, in compatible homogeneous coordinates. Conservation at $p$ is exactly the condition for these three rates to come from one velocity. At a line the same rates, with the opposite sign, determine the motion of the line. Thus the edge space description removes the geometric coordinates from the linearized problem, while retaining enough information to reconstruct the velocities. In particular, a circulation around a cycle moves just the corresponding labels: at every vertex on the cycle the incident outside flag has rate zero, so its prescribed outside neighbour may be held fixed. The chart in Figure~\ref{fig:cycle} integrates this observation into an actual algebraic construction, without assuming that an arbitrary first-order motion integrates.

\paragraph{A quadratic chart for each induced cycle.}
Fix an induced cycle $\Gamma$ alternating $P_i$ and row lines $R_i$ ($i$ modulo $q$), where $R_i$ joins $P_i,P_{i+1}$. The unique outside neighbour of $P_i$ is a carrier $L_i$; the unique outside neighbour of $R_i$ is a point $Q_i$. Repetitions of nonadjacent outside neighbours are allowed. Exactness forces $L_i\ne L_{i+1}$ and $Q_i$ off both carriers. Otherwise two different named lines contain the same two distinct points. Delete the cycle vertices. Each remaining graph component has a vertex of degree at most two and is 2-degenerate; its outside source $B_\Gamma$ is smooth, integral and rational if nonempty, of dimension $2(2n-2q)-(3n-4q)=n$ in total. The additional carrier conditions are opens on it.

The projection through $Q_i$ from $L_i$ to $L_{i+1}$ is the invertible projectivity induced by
\begin{equation}\label{eq:projection}
T_i=Q_i L_{i+1}^{\mathsf T}-(L_{i+1}^{\mathsf T}Q_i)\Id_3.
\end{equation}
Beginning with $v\in L_0$, recover the other points by projections and the row lines by joins. Unit minors give an actual inverse over local rings. The last row says that $v$ is fixed by the return map $M_\Gamma$, in two coordinates on $L_0$. Thus the entire cycle source is an exact open in a $\PP^1$-bundle over $B_\Gamma$ cut by
\begin{equation}\label{eq:quadratic}
F_\Gamma(v)=\det(v,M_\Gamma v)=0.
\end{equation}
The vertical tangent at a stressed point is exactly the one-dimensional cycle-circulation direction: outside velocities vanish, and the remaining edge values form a circulation on the induced cycle. Scalar return is allowed. A chart with scalar return at one point need not be generically scalar.

The key point is that the number of cycle vertices does not affect the degree of the closing equation in the initial point. If $M_\Gamma=\left(\begin{smallmatrix}a&b\\c&d\end{smallmatrix}\right)$ and $v=(X,Y)^\mathsf T$, the closing form is
\[
F_\Gamma(X,Y)=cX^2+(d-a)XY-bY^2.
\]
Its discriminant is $(a+d)^2-4(ad-bc)$. Over the generic outside field there are three possibilities: all coefficients vanish, giving an unrestricted initial point; the nonzero binary form has two distinct roots over the algebraic closure; or it has a single double root. Exactness may delete either or both of the roots, since it is an open condition. The equation itself, rather than the list of roots, is retained. In the last case a nonempty exact open of the generic fibre contains a double point. This observation alone does not bound the multiplicity of a component lying above a special outside locus. For that, we choose the cycle by using the circulation space.

\paragraph{Multiplicity and rationality.}
Work first over an algebraic closure. Consider a nonreduced component, and a general point $x$ on its smooth reduced support away from the other components. Lemma~\ref{lem:flag} identifies the scheme near $x$ with an actual hypersurface. Its support has dimension $n$ and the generic multiplicity $a\ge2$ is the exponent of the local support equation. There is a stress since the scheme is not smooth at $x$. By~\eqref{eq:flow}, some induced-cycle direction is transverse to the $n$-dimensional support tangent space. In its cycle chart the support is therefore a smooth divisor, whose local equation restricts to a simple zero on the $\PP^1$ fibre. The actual equation restricts to a zero of order $a$. The binary quadratic~\eqref{eq:quadratic} is not identically zero on that fibre (the support equation restricts to a simple zero and the unit stays a unit). Hence $a\le2$.

To see the role of transversality, imagine taking a general point of the support and keeping the outside labels of a cycle fixed. A cycle direction tangent to the support could leave the closing polynomial identically zero on that fibre and reveal nothing about its multiplicity. But the support has a proper tangent hyperplane inside the full stressed tangent space. If every cycle in a spanning set lay in this hyperplane, their entire span would lie in it. Choosing a cycle outside the hyperplane instead gives a local parameter along the fibre in which the support has a simple zero. A thickening of multiplicity $a$ must therefore have order $a$ in this same parameter. The degree-two return equation bounds this order. This is why an arbitrary construction sequence with one closing flag is not sufficient by itself: the special choice of closing chart makes the multiplicity visible.

Moreover the support dominates $B_\Gamma$: the differential of the projection on its tangent is an isomorphism at $x$. The generic binary quadratic has one repeated root, rational over $k(B_\Gamma)$ in characteristic zero. It is unique, so the geometric component descends to $k$ and its reduced support is birational to the rational outside base. On a smaller open the double is the product of a base open and $\Spec k[e]/(e^2)$. Since $k$ is infinite, this open has rational points, proving the completed local ring claim.

At any point in a nonsmooth hypersurface chart, the ambient regular local ring is factorial. If the equation is $u\prod_j g_j^{a_j}$ with prime factors $g_j$ and a unit $u$, we have proved $a_j\le2$. The radical is generated by $\prod_j g_j$, whose square is a multiple of the actual equation. Thus the nilradical squares to zero at all points, not only generically. Products of local complete intersections and exact opens remain local complete intersections; for $c$ disconnected cubic components the nilradical is the sum of the $c$ extended square-zero ideals, because the product of their geometrically reduced quotients is reduced. Its $(c+1)$st power vanishes. This proves Theorem~\ref{thm:lower}.

\section{A fixed cycle basis suffices}\label{sec:algorithm}
The previous proof works with any fixed basis of induced-cycle circulations, since it must contain a vector transverse to the support of any nonreduced component. It gives the following exact criterion. A connected cubic scheme is geometrically nonreduced if and only if for some basis cycle with nonempty outside source the generic return is nonscalar, has discriminant zero, and its unique fixed section is exact. Necessity is the transversality argument above; sufficiency follows by restricting the actual quadratic to the generic fibre, where it is a double and the exactness open is nonempty. This also addresses vertical components in an individual chart. The cycle criterion tests identities of a family, not a doubled special fibre.

The criterion can be read as a short decision procedure. For each basis cycle, discard it if the outside exact open is empty. Form its generic monodromy; scalar monodromy does not contribute a repeated root, and a nonzero discriminant excludes one. In the remaining case there is a unique candidate fixed section. If its reconstructed configuration violates an exclusion identically, discard the cycle. Otherwise the generic double is legal and the scheme is nonreduced. If every cycle is discarded, the transversality theorem excludes all nonreduced components. Notably, this tests whether a generic return is parabolic, not whether some particular realization has parabolic return. The latter could merely exhibit a doubled fibre of a reduced total scheme.

To obtain an algorithm, split fundamental cycles of a spanning tree along chords and select an independent basis. Each split preserves the sum of the cycle lengths minus two per cycle, so the total written size is polynomial. On the outside graph, a reverse 2-degeneracy order constructs homogeneous vectors using free three-vectors, a cross product of a neighbour and a free vector for one required incidence, or a cross product of the two neighbours. These division-free circuits dominate the outside source; their nonzero-vector, distinction and nonincidence requirements are polynomial nonidentities. A finite collection of nonempty opens in the integral outside source has nonempty intersection.

Use~\eqref{eq:projection} and multiply the $3\times3$ matrices in order. A nonzero coordinate $j$ of $L_0$ gives a two-column division-free basis matrix $U$ with columns $L_{0,j}e_a-L_{0,a}e_j$ for $a\ne j$. Selecting the same two coordinates in the image restricts the return to a $2\times2$ matrix up to a nonzero scalar. Test scalarity and $\Delta=(\tr M)^2-4\det M$ by PIT. For nonscalar $M$ with $\Delta=0$, any nonzero column of $2M-(\tr M)\Id_2$ represents the unique fixed point by Cayley--Hamilton. Reconstruct the cycle and test all named incidences and exclusions (and all unlisted point triples for the full-matroid version). This is polynomially many circuit tests. The division-free construction and the use of generic pivots are detailed in Section~\ref{sec:details-pit}. Ibarra and Moran's modular straight-line program identity test~\cite[Lemma 2.6]{IbarraMoran} works in randomized polynomial bit complexity, without expanding the exponential-degree polynomials. Amplification per query and a union bound over adaptive calls give BPP. This proves Theorem~\ref{thm:algorithm}; no algorithm for real realizability is asserted.

\subsection{Arithmetic circuits and bit complexity}\label{sec:details-pit}
We give the implementation-independent details to make clear both the exactness and bit-complexity requirements. For a cubic graph with $n$ point and $n$ line vertices, a fundamental cycle basis has $n+1$ cycles. Chord splitting produces at most $O(n^2)$ induced cycles in total: a cycle of length $l$ is split into lengths $l_1,l_2$ with $(l_1-2)+(l_2-2)=l-2$. The signed incidence vectors of the resulting cycles span the circulation space. Select $n+1$ independent vectors by rational linear algebra. All signs and coefficients used in the graph computation have polynomial bit complexity.

For each chosen cycle, delete its vertices and compute a reverse degeneracy order. Interpret homogeneous three-vectors alternately as points or line covectors. Introduce independent free three-vectors when a vertex has zero or one previously constructed neighbours; use the free vector itself or its cross product with the one neighbour, respectively. Use the cross product of the two previous neighbours when there are two. Nonzero-vector tests, pairwise distinctions and all outside forbidden incidences are nonidentity tests. The construction dominates the nonempty outside source: each free-vector map is dominant onto the relevant plane or pencil and a two-neighbour operation is the unique join or meet. Thus it induces an injection of the outside function field into the parameter field. Repeated outside neighbours reuse the same circuit. Since the outside base is integral, generic nonvanishing of each of finitely many functions guarantees their simultaneous nonvanishing on an open. If a required outside condition fails identically, this chart has no exact source.

For each projection, test that the adjacent carriers are distinct and that its centre is on neither carrier. With these tests passed, use the matrices $T_i$ of~\eqref{eq:projection}. Let $T=T_{q-1}\cdots T_0$. If the nonzero coordinate of $L_0$ chosen by PIT is $j$, use the basis $U$ of Section~\ref{sec:algorithm}. Let $S$ select the other two coordinates, so $SU=L_{0,j}\Id_2$. Then $M=STU$ represents the return projectivity up to that nonzero scalar. Test its two off-diagonal entries and difference of diagonal entries for scalarity. If nonscalar, test its discriminant. When the discriminant is identically zero, $2M-(\tr M)\Id_2$ is nonzero of rank one, its square is zero, and its image equals its kernel. Select a nonzero column $z$ by PIT, set $P_0=Uz$, and recover the remaining $P_i$ by the $T_i$ in order and the $R_i$ by joins. The final $P_q$ represents closure, not a further label. Check all vectors are nonzero, all prescribed incidences are identities, and all exactness conditions are nonidentities (for vector distinction, at least one cross-product coordinate is nonzero). In the full-matroid case check each unspecified triple determinant. No additional equations constrain the outside base at this step. Pivots only restrict a dense open; a component dominating the base cannot escape such a restriction.

This exact-oracle procedure accepts nonreducedness if one basis cycle succeeds. It is correct by the fixed-basis criterion of Section~\ref{sec:algorithm}. The number of circuits and gates, including all $O(n^3)$ triple tests per cycle, is polynomial. Shared intermediate gates are used rather than expanded polynomial expressions. Ibarra--Moran's modular algorithm for integer straight-line programs~\cite[Lemma 2.6]{IbarraMoran} supplies a randomized polynomial-bit-time implementation of each identity test despite possible exponential degree and coefficient height. If at most $N$ adaptive queries are made, amplify each to error at most $1/(3N)$, using fresh randomness. Conditional on the earlier query transcript the next circuit is fixed; the union bound gives probability at least $2/3$ of all answers being correct. This proves the BPP claim without assuming a deterministic PIT algorithm or a one-sided-error decision procedure. The uniform algorithm is a theoretical construction, not an implementation benchmark.

\section{Degree four: an ordinary double block}\label{sec:block}
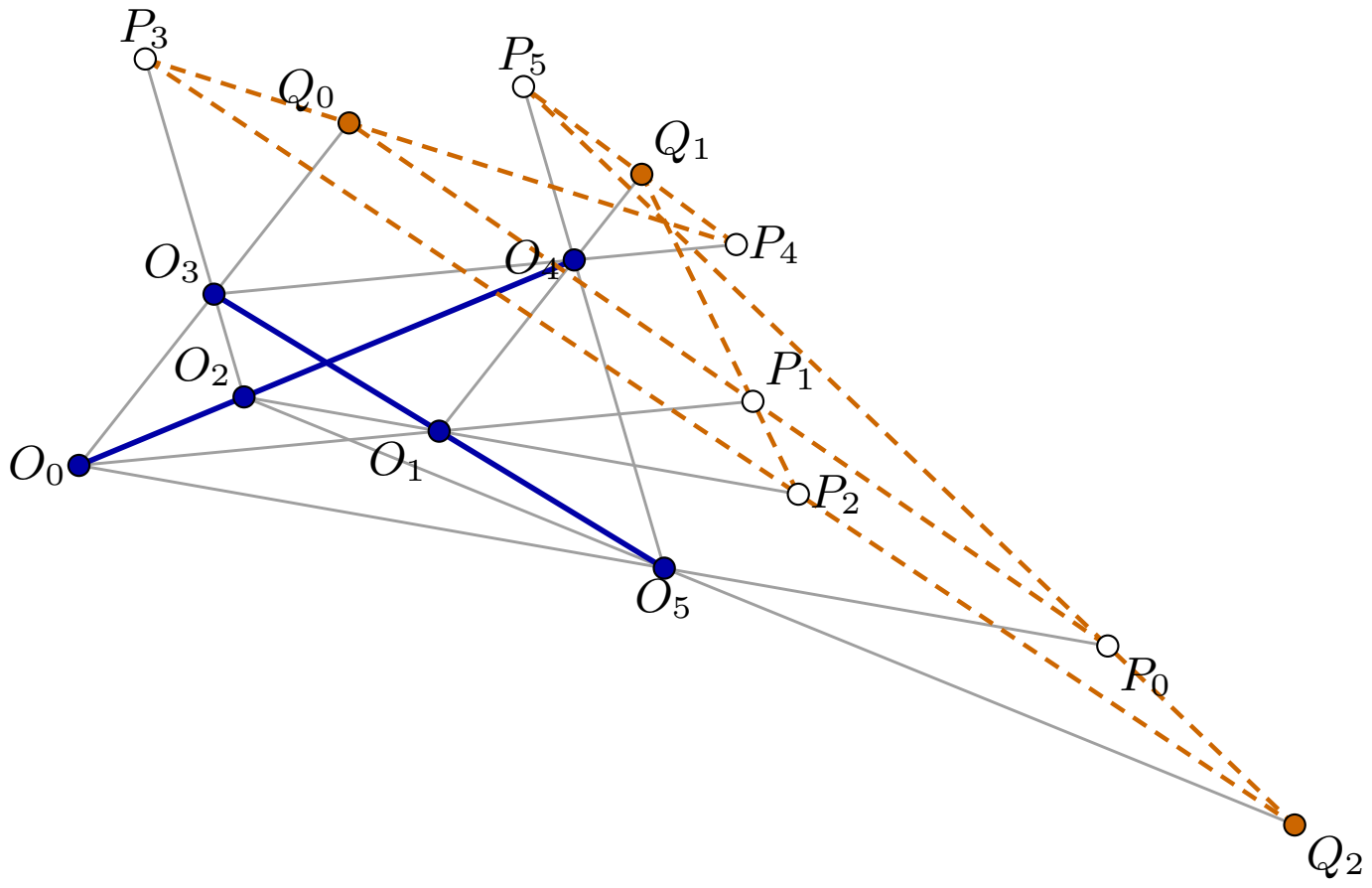
\begin{figure}[htbp]
\centering
\begin{tikzpicture}[x=8.1cm,y=5.1cm,font=\footnotesize]
\coordinate (O0) at (0.0000000,0.4694118);
\coordinate (O1) at (0.2962963,0.5141176);
\coordinate (O2) at (0.1358025,0.5588235);
\coordinate (O3) at (0.1111111,0.6929412);
\coordinate (O4) at (0.4074074,0.7376471);
\coordinate (O5) at (0.4814815,0.3352941);
\coordinate (P0) at (0.8462402,0.2336898);
\coordinate (P1) at (0.5543608,0.5530550);
\coordinate (P2) at (0.5917508,0.4318182);
\coordinate (P3) at (0.0545809,1.0000000);
\coordinate (P4) at (0.5407407,0.7577647);
\coordinate (P5) at (0.3657407,0.9639706);
\coordinate (Q0) at (0.2222222,0.9164706);
\coordinate (Q1) at (0.4629630,0.8494118);
\coordinate (Q2) at (1.0000000,0.0000000);
\draw[gray!75,line width=.55pt] (O0)--(P0);
\draw[gray!75,line width=.55pt] (O0)--(P1);
\draw[gray!75,line width=.55pt] (O2)--(P2);
\draw[gray!75,line width=.55pt] (O2)--(P3);
\draw[gray!75,line width=.55pt] (O3)--(P4);
\draw[gray!75,line width=.55pt] (O5)--(P5);
\draw[gray!75,line width=.55pt] (O0)--(Q0);
\draw[gray!75,line width=.55pt] (O1)--(Q1);
\draw[gray!75,line width=.55pt] (O2)--(Q2);
\draw[blue!65!black,line width=1.05pt] (O0)--(O4);
\draw[blue!65!black,line width=1.05pt] (O3)--(O5);
\draw[orange!80!black,densely dashed,line width=.85pt] (P0)--(Q0);
\draw[orange!80!black,densely dashed,line width=.85pt] (P2)--(Q1);
\draw[orange!80!black,densely dashed,line width=.85pt] (P3)--(Q2);
\draw[orange!80!black,densely dashed,line width=.85pt] (P3)--(P4);
\draw[orange!80!black,densely dashed,line width=.85pt] (P4)--(P5);
\draw[orange!80!black,densely dashed,line width=.85pt] (P5)--(Q2);
\filldraw[fill=blue!65!black] (O0) circle (2pt) node[left,inner sep=2pt,black] {$O_0$};
\filldraw[fill=blue!65!black] (O1) circle (2pt) node[below left,inner sep=2pt,black] {$O_1$};
\filldraw[fill=blue!65!black] (O2) circle (2pt) node[above left,inner sep=2pt,black] {$O_2$};
\filldraw[fill=blue!65!black] (O3) circle (2pt) node[above left,inner sep=2pt,black] {$O_3$};
\filldraw[fill=blue!65!black] (O4) circle (2pt) node[left,inner sep=2pt,black] {$O_4$};
\filldraw[fill=blue!65!black] (O5) circle (2pt) node[below,inner sep=2pt,black] {$O_5$};
\filldraw[fill=white,draw=black] (P0) circle (2pt) node[below right,inner sep=2pt,black] {$P_0$};
\filldraw[fill=white,draw=black] (P1) circle (2pt) node[above right,inner sep=2pt,black] {$P_1$};
\filldraw[fill=white,draw=black] (P2) circle (2pt) node[right,inner sep=2pt,black] {$P_2$};
\filldraw[fill=white,draw=black] (P3) circle (2pt) node[above,inner sep=2pt,black] {$P_3$};
\filldraw[fill=white,draw=black] (P4) circle (2pt) node[right,inner sep=2pt,black] {$P_4$};
\filldraw[fill=white,draw=black] (P5) circle (2pt) node[above,inner sep=2pt,black] {$P_5$};
\filldraw[fill=orange!80!black] (Q0) circle (2pt) node[above left,inner sep=2pt,black] {$Q_0$};
\filldraw[fill=orange!80!black] (Q1) circle (2pt) node[above right,inner sep=2pt,black] {$Q_1$};
\filldraw[fill=orange!80!black] (Q2) circle (2pt) node[below right,inner sep=2pt,black] {$Q_2$};
\end{tikzpicture}
\caption{The rational 15-point witness of Section~\ref{sec:details-block}, in a finite affine chart (a projective change followed by affine rescaling). Blue solid segments depict the two reference axes, thin grey segments the nine carrier triples, and dashed orange segments the six projection rows. Segments depict incidences, not a segment-representation problem. The open circles are $P$ labels; the orange and blue points are $Q$ and $O$ labels.}\label{fig:block}
\end{figure}

Use six reference labels $O_i$, six labels $P_i$ (indices modulo six), and three labels $Q_j$. Prescribe the 17 triples
\begin{equation}\label{eq:block}
\begin{gathered}
(P_i,P_{i+1},Q_{i\bmod3}),\quad (O_{i-1},O_i,P_i)\quad(0\le i<6),\\
(O_j,O_{j+3},Q_j)\ (0\le j<3),\qquad (O_0,O_2,O_4),\ (O_1,O_3,O_5).
\end{gathered}
\end{equation}
The block can be viewed as a six-step cycle on the $P$ labels, with opposite projection rows sharing the same $Q$ label. The carrier for a step is determined by reference points, rather than frozen as external data. In particular, the six cycle carriers form the successive joins of the reference hexagon, and the three control carriers join opposite reference labels. The two axes make the reference hexagon a configuration of two ordered collinear triples. Figure~\ref{fig:block} shows an exact rational instance. Keeping these reference labels as variables in the incidence equations is what allows the square to persist in the ordinary moving realization scheme.

Every $O_i$ has degree four and each $P_i,Q_j$ degree three. The two reference axes force $O_0,O_1,O_2,O_3$ to be a projective frame by named exclusions. Normalize them to $e_1,e_2,e_3,(1,1,1)$, respectively, with $O_4=(a,0,1), O_5=(1,b,1)$. Use $Q_j=O_j+t_jO_{j+3}$, $(t_0,t_1,t_2)=(t,u,v)$, and $P_0=xO_0+O_5$. Exactness makes $a,b,a-1,b-1,t,u,v,x$ units. The first five row projections recover $P_1,\ldots,P_5$. In the basis $(O_0,O_5)$ the return matrix is
\begin{equation}\label{eq:blockmatrix}
M=D\Id_2+\kappa\begin{pmatrix}-cd&-d^2\\ c^2&cd\end{pmatrix},\quad
\begin{gathered}
c=t((b-1)uv-1),\quad d=a(b-1)tu+1,\\
\kappa=ab(a-1),\qquad D=\kappa(b-1)tuv.
\end{gathered}
\end{equation}
The actual closing equation is $(cx+d)^2=0$, since $\kappa$ is a unit. Set $e=cx+d$ and solve for $a$ using the unit coefficient $(b-1)tu$. Hence the entire framed exact source is $U\times\Spec D_1$, where $U$ is a nonempty open of $\GG^5$. The elimination is scheme-theoretic: every recovery uses a unit minor and every remaining exclusion is open. In a nilpotent extension a function is invertible exactly when its reduction is invertible. Section~\ref{sec:details-block} gives the matrix identity, a rational realization, the full-triple check and connectivity proof. In particular the stronger full-matroid open is nonempty. The reference moduli remain free; the double is not a fixed-carrier special fibre.

The return identity has a particularly useful interpretation: the nilpotent part is an outer product $\kappa(-d,c)^\mathsf T(c,d)$, with zero trace and square zero. The quadratic is therefore a square even as the reference and control parameters vary; no specialization of those parameters is used to force a repeated root. The coefficient of $a$ in $cx+d$ is invertible, so replacing $a$ by $e$ is a genuine coordinate change on the chart. This gives a smooth reduced support and a transverse square-zero variable. In particular the nine degree-three labels are available for further ordinary triple incidences without changing the reference construction. The challenge in using them is not to preserve the reduced drawing alone but to ensure that newly imposed equations do not eliminate the variable $e$.

\subsection{Return-matrix calculation and rational witness}\label{sec:details-block}
We detail the actual-ring calculation for~\eqref{eq:blockmatrix}. The two axes are distinct, and a reference point on either axis is forbidden on the other. Thus the four reference labels specified in Section~\ref{sec:block} form a frame everywhere. The intersection of the normalized axes is $(1,0,1)$; point distinctions and exclusions give the unit conditions for $a,b,a-1,b-1$. The carrier endpoints determine the carrier lines with covectors, in order,
\[
\begin{array}{c|rrr}
 i&\multicolumn{3}{c}{\ell_i^\mathsf T}\\\hline
0&0&1&-b\\1&0&0&1\\2&1&0&0\\3&1&-1&0\\
4&1&a-1&-a\\5&b&a-1&-ab
\end{array}
\]
The matching carrier lines are the joins of $O_j,O_{j+3}$. Since both endpoints differ from the matching point, the parameter $t_j$ in its normalized linear combination is a unit, and similarly $x$ is a unit. The nine carrier lines are distinct cross-joins between the two axis triples. The projection formula~\eqref{eq:projection} uses only invertible projectivities on the exact open. The following multiplication gives an entirely explicit verification of the return identity:
\[
\begin{split}
B_0&=\begin{pmatrix}1&1\\0&b\\0&1\end{pmatrix},\qquad
E_0=\begin{pmatrix}1&0&-1\\0&0&1\end{pmatrix},\\
T_i&=Q_{i\bmod3}\ell_{i+1}^{\mathsf T}
 -(\ell_{i+1}^{\mathsf T}Q_{i\bmod3})\Id_3,\qquad
M=E_0T_5T_4T_3T_2T_1T_0B_0,
\end{split}
\]
where $\ell_6=\ell_0$. Substituting the three displayed $Q_j$ formulas and multiplying yields~\eqref{eq:blockmatrix}. The rank-one term there is $(-d,c)^\mathsf T(c,d)$, hence has square zero, and $\det((X,Y)^\mathsf T,M(X,Y)^\mathsf T)=\kappa(cX+dY)^2$. These polynomial identities can be checked by multiplication over $\QQ[a,b,t,u,v]$. This verifies the ideal, not only the vanishing of its radical.

At $a=2,b=3,t=2,u=3,v=5,x=-25/58$ one has $c=58,d=25$. Primitive integer representatives of the resulting points are given below. We normalize a primitive integer vector by making its first nonzero entry positive. All references to primitive rational vectors below use this convention.
\begin{center}
\begin{tabular}{c@{\quad}rrr|c@{\quad}rrr}
$O_0$&1&0&0&$P_0$&33&174&58\\
$O_1$&0&1&0&$P_1$&27&-58&0\\
$O_2$&0&0&1&$P_2$&0&125&27\\
$O_3$&1&1&1&$P_3$&125&125&96\\
$O_4$&2&0&1&$P_4$&49&-9&20\\
$O_5$&1&3&1&$P_5$&59&27&34\\\hline
$Q_0$&3&2&2&$Q_1$&6&1&3\\
$Q_2$&5&15&6&&&&
\end{tabular}
\end{center}
The exact check is specified in Section~\ref{sec:certificates}: all 455 determinants vanish precisely on the 17 rows of~\eqref{eq:block}. In particular the $Q$ labels form a basis, no other labelled point lies on any $Q_iQ_j$, and the three outgoing pairs used in Section~\ref{sec:upper} are disjoint ordinary two-point flats. Exactness of the full matroid means these same conditions hold throughout its scheme.

The connectivity can also be established without a coordinate check. Before adding the two axis vertices, the Levi graph comprises two subdivisions of $K_{3,3}$, joined by a matching between their nine subdivision vertices. In the first layer, the row vertices of the six cyclic triples form the Hamiltonian cycle of the row graph $K_{3,3}$, with opposite vertices paired by the $Q_j$ labels. In the second, the six $O_i$ vertices form the analogous cycle and opposite pairs; their carrier lines are subdivision vertices. If a vertex is deleted in each layer, both layers remain connected by 2-connectivity of the subdivided $K_{3,3}$, and surviving matching edges join them. If two vertices are deleted in one layer, every component of that layer contains a surviving subdivision vertex (an original vertex has three such neighbours). It is joined to the intact layer. Finally each added axis vertex has three distinct neighbours, so preserves 3-connectivity. Line degree three gives equality.

\section{Preserving nilpotents under gluing}\label{sec:upper}
For a chain of $k$ disjoint blocks, add three connectors at every successive pair, joining the old pairs $(P_0,P_2),(P_1,P_4),(P_3,P_5)$ to the new anchors $Q_0,Q_1,Q_2$, respectively. These pairs are two-point flats; the new anchors form a basis and no other point is on an anchor-pair line. The relative projectivity is specified by three freely chosen points on the three old secants and two nonzero column scales. Exactness can be achieved simultaneously by varying the scales and the three images. This gives the entire framed chain scheme as an open of $\GG^{10k-5}\times\Spec D_k$. Its Levi graph is three-connected: each block is three-connected and the three links use distinct ports. The chain proof and the two-anchor variant are in Section~\ref{sec:details-glue}.

For clarity, consider one link between two shapes. After choosing a frame in each shape, its relative placement is an element of $\PGL_3$. A projectivity sends the ordered anchor basis to three independent image columns, with the two relative column scales free. Requiring the three anchor images to lie on the three old secants fixes one condition per column. Each secant has a one-dimensional choice of image, giving three image parameters plus the two scales. In the actual chart of Section~\ref{sec:details-glue}, these five parameters are independent of the shape rings, including their nilpotents. The remaining exactness conditions are open, and the free scales and image positions avoid each unwanted mixed incidence on this same parameter space. Thus the link adds ordinary smooth parameters and leaves both blocks' infinitesimal algebras intact. This is not the fibre product obtained by identifying the nilpotent variables of two blocks.

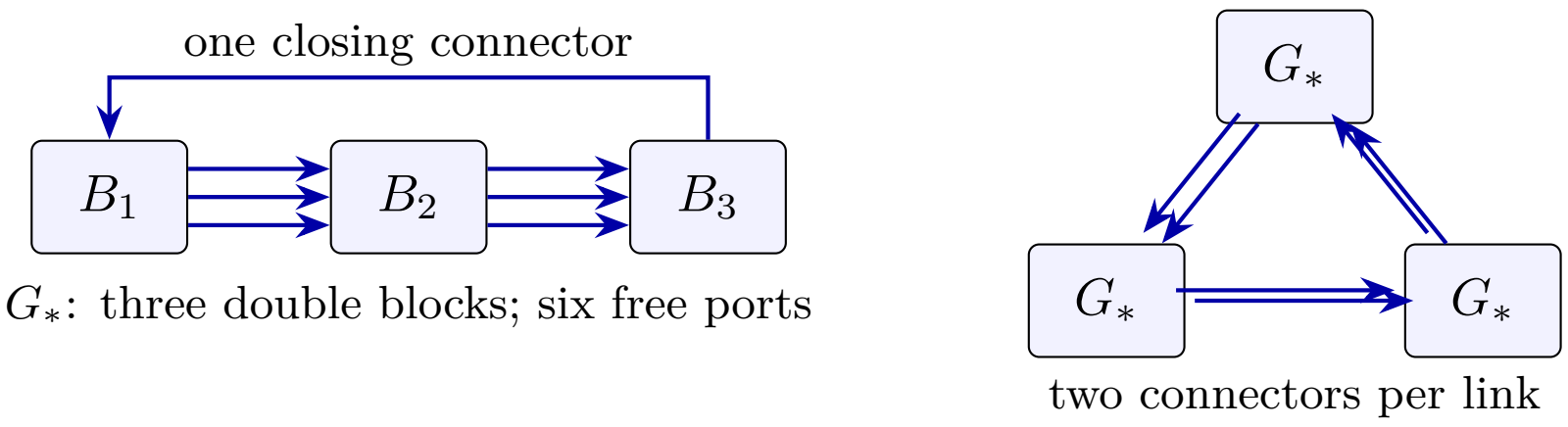
\begin{figure}[htbp]
\centering
\begin{tikzpicture}[x=1cm,y=1cm,>=Stealth,font=\small,block/.style={draw,rounded corners=2pt,minimum width=1.05cm,minimum height=.76cm,fill=blue!5},link/.style={thick,blue!65!black}]
\node[block] (A) at (0,0) {$B_1$};\node[block] (B) at (2.02,0) {$B_2$};\node[block] (C) at (4.04,0) {$B_3$};
\foreach \y in {-.19,0,.19}{\draw[link,->] ($(A.east)+(0,\y)$)--($(B.west)+(0,\y)$);\draw[link,->] ($(B.east)+(0,\y)$)--($(C.west)+(0,\y)$);}
\draw[link,->] (C.north) -- ++(0,.42) -| (A.north);
\node[font=\footnotesize] at (2.02,1.03) {one closing connector};
\node[font=\footnotesize] at (2.02,-.74) {$G_*$: three double blocks; six free ports};
\begin{scope}[shift={(8.0,0)}]
\node[block] (D) at (0,.88) {$G_*$};\node[block] (E) at (-1.27,-.7) {$G_*$};\node[block] (F) at (1.27,-.7) {$G_*$};
\foreach \a/\b in {D/E,E/F,F/D}{\draw[link,->,transform canvas={xshift=1.8pt}] (\a)--(\b);\draw[link,->,transform canvas={xshift=-1.8pt,yshift=2pt}] (\a)--(\b);}
\node[font=\footnotesize] at (0,-1.35) {two connectors per link};
\end{scope}
\end{tikzpicture}
\caption{Schematic construction for exact degree four. Left: three 15-point blocks $B_j$ joined by three connectors per successive pair and one closing connector. Right: a cyclic assembly of the resulting 45-point blocks with two connectors per link (three blocks shown). An arrow represents one added triple, not a geometric segment.}\label{fig:gluing}
\end{figure}

To obtain exact degree four, take a chain of three blocks and add just one closing connector, from the last pair $(P_3,P_5)$ to the first $Q_2$. Denote the resulting 45-point, 58-row block by $G_*$. Its six remaining ports are the first $q_0=Q_0,q_1=Q_1$ and the last two pairs $(a_0,b_0)=(P_0,P_2),(a_1,b_1)=(P_1,P_4)$. Write $L_i=a_i b_i$ and $w=L_0\cap L_1$. On a nonempty rational exact open, $w,q_0,q_1$ form a basis. Solving the one closing incidence for one of the column scales gives the framed source of $G_*$ as an open of $\GG^{24}\times\Spec D_3$. Its rational certificate and the unit formula are in Section~\ref{sec:details-regular}.

Figure~\ref{fig:gluing} separates the two levels of the construction. Initially each basic block has nine unused incidences at degree-three points. Each connector uses two old ports and one new port. In the three-block chain the two successive links consume eighteen of the twenty-seven spare incidences. The extra closing connector consumes three more, leaving six. They consist exactly of two incoming anchors and four outgoing secant endpoints. The closing equation has an invertible pivot in a smooth placement variable, rather than in a shape variable. This accounts for the change from 25 to 24 ordinary framed parameters and for the persistence of the three square-zero factors.

Arrange $m$ copies of $G_*$ in a cycle and add the two triples $(a_i^{j},b_i^{j},q_i^{j+1})$ for each link ($i=0,1$). Every remaining port is used once, giving $45m$ points and $60m$ triples, all point degrees four. Two adjacent relative projectivities can be factored with their product prescribed: on a specified unit open, the space of factorizations has a rational four-parameter chart over the target and block-shape base. Its inverse is regular over rings with nilpotents (Section~\ref{sec:details-factor}). Thus the cyclic closure can be eliminated without imposing any closed equation on the shape variables. The framed scheme on this chart is an open of $\GG^{24m}\times\AffineSpace^{6(m-2)+4}\times\Spec D_{3m}$.

There is also a useful dimension check for this last gluing step. A two-connector attachment imposes two flags on an eight-dimensional relative projectivity, leaving six relative parameters. In a cycle the product of the projectivities must be the identity, which naively costs eight more parameters. Dimension counting is not a proof of independence, especially over a nonreduced base. The two-factor chart proves the independence constructively: for a prescribed product, choose the image of the middle intersection point (two affine parameters) and two nonzero column coefficients. Solve the two first-link flag equations by an invertible $2\times2$ system. The recovered first projectivity and the prescribed product determine the second. This provides four parameters for the last pair instead of twelve. The inverse is defined by unit operations, so the resulting $6m-8$ relative parameters remain smooth over the entire block-shape base. Adding the $24m$ shape parameters gives the dimension in the theorem.

Nonemptiness with all unintended triples excluded is essential. We give rational two- and three-block cyclic seeds. For longer cycles, use weak cyclic words made from these seed factors; every two adjacent factors have smooth product map. There is a single rational irreducible component through the weak seed. Given a forbidden triple, some cyclic gap between its at most three marked blocks contains at least two links when $m\ge4$. Forget this gap: the chosen component dominates the retained path because the omitted product is smooth at the seed. The path exactness lemma shows that the forbidden determinant is not identically zero on this component. The same holds for coincidences. Hence one nonempty open avoids \emph{all} bad conditions, and its rational chart gives rational points. This argument is detailed in Section~\ref{sec:details-regular}; it does not rely on extrapolating finite tests.

The gap argument is needed because a rational parametrization of the closed cycle does not itself imply that all cross-block incidences can be avoided. A forbidden triple depends on at most three blocks, so a gap of length at least two can be removed without losing any of its labels. Relative placement along the retained path can be chosen exactly by the open attachment lemma. Smooth factorization through the missing gap ensures that the path parameter space is dominated by the same component of the cyclic placement scheme through the weak seed. Therefore a forbidden determinant is a nonzero function on that component. This holds separately for every unwanted triple and pairwise coincidence. Since their number is finite, their open complements intersect; the rational chart then supplies a rational point in the intersection. The exactness proof and the actual-ring calculation address different issues, and both are needed.

Deleting any two Levi vertices leaves every block connected and destroys at most two interblock links. The cycle of blocks with two parallel links per step remains connected; every surviving connector has a neighbour. The triple-line degree bounds connectivity above by three. This proves Theorem~\ref{thm:upper}. On the product open the squarefree monomials in $3m$ nilpotents form a basis of $D_{3m}$. Thus the generic length is $2^{3m}$ and $(\sum e_i)^{3m}=(3m)!\prod e_i\ne0$ while the next power vanishes.

\subsection{Exact projective attachments}\label{sec:details-glue}
We prove the two attachment lemmas used in the regular-family construction. In a finite old point set choose three disjoint pairs $(a_i,b_i)$ with distinct two-point joins $L_i$, and in the new set choose noncollinear anchors $q_i$ such that no other new point is on an anchor-pair join. Put $Q=[q_0,q_1,q_2]$. The projectivities attaching the anchors to the three lines, with images distinct from their endpoints, have the actual parametrization
\begin{equation}\label{eq:3anchor}
h=R\,\operatorname{diag}(1,s_1,s_2)Q^{-1},\qquad
R=[a_i+\lambda_i b_i]_{i=0}^2.
\end{equation}
Here $\lambda_i,s_j$ are units and $\det R$ is inverted. This is an open in a five-dimensional torus. It is nonempty since one can choose noncollinear images on the three distinct lines. The inverse takes endpoint-complement coordinates of the anchor images and the two relative column scales; it works over local rings since all relevant coordinates are units.

For any non-anchor new point, its three coordinates in $Q$ are nonzero; varying the two scales moves its image densely in the plane. An anchor image varies densely in its prescribed old line, which contains only the two endpoints. This rules out unwanted coincidences and triples of two old points and one new point. For a line through two new points, let $n=(n_0,n_1,n_2)$ be its covector in the $Q$ basis. Its image covector in the $R$ basis is $(n_0,n_1/s_1,n_2/s_2)$. With three nonzero entries the image varies densely in the dual plane. With two it moves in the pencil through the corresponding image anchor (which can be chosen different from any specified old point). With one nonzero entry it is the join of two independently varying images on distinct old lines. No such line is forced through a specified old point: in the last case choose the first image outside the second line and different from that point, then choose the second image outside their join. The noncollinear-image constraint is also a nonempty open. Hence every bad mixed triple is proper on the same irreducible parameter space. Their finitely many complements intersect, and over $\QQ$ rational points are dense in this open of a torus.

The chain theorem now follows by applying~\eqref{eq:3anchor} successively. Its unused outgoing secants stay two-point flats by the mixed exactness just proved. Each individual block shape has five smooth parameters and one independent square-zero parameter. Fix the first frame; each attachment has five ordinary relative parameters and the inverse applies to every exact realization of the full-matroid chain. Thus the entire framed chain is an open of $\GG^{10k-5}\times\Spec D_k$. The nilpotent ideal is nilpotent of index $k+1$, so any remaining invertibility conditions depend only on the reduced parameters; the open is a product. There are $15k$ points and $20k-3$ rows, with exactly nine degree-three points and all others degree four. After deleting two Levi vertices, the internal graphs remain connected and at least one of the three disjoint-port connectors at each step survives. Every surviving connector has a neighbour, giving connectivity three. The chain with $k=2$ already proves sharpness of $\NN^2=0$ as a bound on connected sources.

For the two-anchor variant, assume only two disjoint old pairs with distinct two-point joins and two distinct anchors whose join contains no other new point. Extend the anchors to a basis $Q$. The attaching space $W$ has the actual six-parameter chart
\begin{equation}\label{eq:2anchor}
h=[a_0+\lambda_0 b_0,\ s(a_1+\lambda_1 b_1),\ v]Q^{-1},
\end{equation}
with $\lambda_0,\lambda_1,s$ units, a free vector $v$ and nonzero determinant. In the larger weak space one may allow images at endpoints, using other charts; the same two linear flag equations on projective matrix entries define an open of a projective six-space. For exact attachments we use~\eqref{eq:2anchor}. A non-anchor has nonzero third coordinate, so varying $v$ moves it densely in the plane. Each anchor moves along its indicated line, which is an ordinary two-point flat. For a given old point $p$ and a given new joining line, choose the first two image columns $r_0,sr_1$ with $p\notin r_0r_1$, possible because their carrier lines are distinct. Then varying $v$ makes the preimage of $p$ sweep the affine open complementary to $q_0q_1$: for preimage $(X,Y,1)$ in the $Q$ basis choose $v=p-Xr_0-Ysr_1$. The determinant is nonzero and that affine open is not contained in the new joining line. This proves simultaneous finite avoidance and rational exactness, just as for three anchors.

\subsection{The two-factor projectivity chart}\label{sec:details-factor}
Consider three blocks $A,B,C$ with outgoing lines $L_i^A,L_i^B$ and incoming points $q_i^B,q_i^C$, $i=0,1$. In the middle block let $w=L_0^B\cap L_1^B$ and assume $w,q_0^B,q_1^B$ form a basis. Choose representatives $a\in L_0^B$, $b'\in L_1^B$ so that $J=[w,a,b']$ is invertible. Write
\[
J^{-1}q_i^B=(u_i,v_i,t_i)^\mathsf T,\qquad E=\begin{pmatrix}v_0&t_0\\ v_1&t_1\end{pmatrix}.
\]
The determinant of $E$ is a unit by the basis condition. Fix an invertible representative of a target projectivity $g$, and write $p_i=gq_i^C$. To factor $g=h_1h_2$ with the two requisite flags at each link, take a point $z$ on an affine chart of the plane and units $\beta,\eta$, with
\[
\det[z,p_0,p_1]\ne0,\qquad L_i^A(z)\ne0\quad(i=0,1).
\]
The following equations specify $\alpha,\gamma$ uniquely:
\begin{equation}\label{eq:factorlinear}
E\begin{pmatrix}\alpha\\\gamma\end{pmatrix}
=\left(-u_i-\frac{v_i\beta L_i^A(p_0)+t_i\eta L_i^A(p_1)}{L_i^A(z)}\right)_{i=0,1}.
\end{equation}
Now put
\begin{equation}\label{eq:factor}
h_1=[z,\alpha z+\beta p_0,\gamma z+\eta p_1]J^{-1},\qquad h_2=h_1^{-1}g.
\end{equation}
The invertible image basis has determinant $\beta\eta\det[z,p_0,p_1]$. The two equations~\eqref{eq:factorlinear} give $h_1q_i^B\in L_i^A$. The two middle carrier images are the lines $zp_i$, giving $h_2q_i^C\in L_i^B$. Conversely, for any such pair of projectivities in the stated open, normalize a lift of $h_1$ by $h_1w=z$ with its chosen coordinate one. Since $h_1L_i^B=zp_i$, the second and third columns in~\eqref{eq:factor} have unique displayed coefficients, and $\beta,\eta$ are units. The first attachment equations recover~\eqref{eq:factorlinear}. All these maps and both inverse compositions use unit minors and work over arbitrary local coefficient rings. In particular, the chart is an open of a four-dimensional rational smooth parameter space over the entire target and block-shape base, including any nilpotents in that base. This proves the needed relative product chart, not merely surjectivity of a differential.

For fixed identical blocks write $W$ for their attaching space and put
\begin{equation}\label{eq:Wgood}
W^\circ=\{h\in W:L_i(hw)\ne0,\ hq_i\ne w\ (i=0,1)\}.
\end{equation}
For $h_1,h_2\in W^\circ$, the point $z=h_1w$ obeys the first-link line conditions, and $w,h_2q_0,h_2q_1$ are noncollinear because the latter two are on distinct lines through $w$ but are not $w$. Their images under $h_1$ are $z,gq_0,gq_1$. Thus the chart applies at every such pair. Product of any word of length at least two in $W^\circ$ is smooth at that word, since one can vary the first two factors in the chart with all others fixed.

\subsection{Rational exactly-four families}\label{sec:details-regular}
First we verify the shape space and a rational seed of $G_*$. Start with the three-block chain and add just the last-to-first connector described in Section~\ref{sec:upper}. With the first frame fixed, let the consecutive relative projectivities be $h_0,h_1$. In~\eqref{eq:3anchor} for $h_1$, put $n_i=L(Q_i)$, where $L$ is the last outgoing line $P_3P_5$ in the last block's own coordinates, and put $\alpha=R^{-1}h_0^{-1}Q_2^0$. In these coordinates the closing equation is
\[
n_0\alpha_0+n_1\alpha_1/s_1+n_2\alpha_2/s_2=0.
\]
All $n_i$ are units by the two-point flat condition, and each $\alpha_i$ is a unit: otherwise $Q_2^0$ would be on an unlisted pair line of the last block's three $Q$ points. The two scales are units, so the equation eliminates exactly one scale via
\begin{equation}\label{eq:closing}
s_2=\frac{-n_2\alpha_2s_1}{n_0\alpha_0s_1+n_1\alpha_1}.
\end{equation}
Its denominator is a unit at every exact realization, by the equation itself. This is a mutually inverse chart over the remaining shape parameters; it preserves the three independent nilpotents. The original chain had 25 ordinary framed parameters, so the open block has 24. Restrict further by $w=L_0\cap L_1$ not on $q_0q_1$, an open condition. Hence its framed source is $V_*\times\Spec D_3$, $V_*\subseteq\GG^{24}$ open.

For a rational exact shape of $G_*$ use the 15 points of Section~\ref{sec:details-block} and place three copies by $\Id,H_1,H_1H_2$, with
\[
\begin{gathered}
H_1=\begin{pmatrix}21723&13127&-45530\\-16096&-6484&32960\\6680&4834&-14238\end{pmatrix},\\[2pt]
H_2=\begin{pmatrix}
723095860566&632333477189&-1726245231215\\
1635981339312&1014384546151&-3587435839575\\
748327382484&553381810531&-1707327789585
\end{pmatrix}.
\end{gathered}
\]
Normalize each point to a primitive vector. This shape is exact for all 58 rows, and $w,q_0,q_1$ form a basis; the finite certificate is in Section~\ref{sec:certificates}. In particular the added restriction does not make $V_*$ empty. For an alternative construction of the matrices, take the image secants of the base block with parameters $(2,2,5)$ and scales $(5,7)$ for $H_1$ in~\eqref{eq:3anchor}; for $H_2$ use $(2,7,3)$, first scale one and second scale $-1651420875/102126316$, from~\eqref{eq:closing}. Connectivity of $G_*$ follows from connectivity of the chain and the extra line having three distinct neighbours.

\paragraph{Small cyclic seeds.}
For the fixed shape of $G_*$ just specified, use the primitive point representatives and raw cross products for the two outgoing covectors $L_i$ and their intersection $w$. Here $q_i=Q_i^0$ for $i=0,1$, and $(a_0,b_0)=(P_0^2,P_2^2)$, $(a_1,b_1)=(P_1^2,P_4^2)$. Let $p=(4,-4,5)^\mathsf T$ and set
\begin{equation}\label{eq:involution}
\rho_i=2 L_i(p)q_i-L_i(q_i)p,\quad \ell=\rho_0\times\rho_1,\qquad R=(\ell^\mathsf T p)\Id_3-2p\ell^\mathsf T.
\end{equation}
The scalar $\ell^\mathsf T p$ is nonzero and $R^2=(\ell^\mathsf T p)^2\Id_3$. Normalize $R$ as a primitive matrix, using the first nonzero entry in row-major order. For a word of length three define
\begin{equation}\label{eq:thirdfactor}
C=[a_0+7b_0,\ a_1+b_1,\ (-6,7,3)^\mathsf T]
[q_0,q_1,Q_2^0]^{-1}
\end{equation}
and normalize $C$ in the same way. Apply~\eqref{eq:factor} with all three blocks the same, $J=[w,a_0,a_1]$, $g=\operatorname{adj}(C)$, $z=(0,7,7)^\mathsf T$, $\beta=4$, $\eta=3$. Normalize the resulting $A=h_1,B=h_2$. The word $(A,B,C)$ has projective product identity. Both the two-word $(R,R)$ and the three-word $(A,B,C)$ are in $W^\circ$; their configurations, with block placements the successive partial products starting from identity, are rational and have precisely the prescribed triples. The tests in Section~\ref{sec:certificates} verify the unit conditions, the product identities and all triples. The factor chart holds with $z$ normalized to its second coordinate and $\beta,\eta$ divided by seven; this does not change the projectivity.

\paragraph{Arbitrary lengths.}
Let $C_m$ be the weak cyclic attaching scheme of words in the fixed attaching space with product identity. For even $m$ use $m$ copies of $R$, and for odd $m\ge3$ use $(A,B,C)$ followed by an even number of copies of $R$. These are weak seeds; for large $m$ repeated placements are not exact realizations. All factors lie in $W^\circ$. At the seed the product is smooth by Section~\ref{sec:details-factor}, and the fibre is smooth of dimension $6m-8$ there. Let $Z$ be its unique geometric irreducible component through that point. On the chart obtained by keeping the first $m-2$ factors and factoring the inverse of their product into the last two, $Z$ has a rational dense open over $\QQ$ (four free parameters for the last pair, six for every earlier factor). In particular, the seed defines the same component over $\QQ$ and rational points are dense on it.

For $m\ge4$, a triple of labels from distinct blocks, or a mixed pair, marks at most three blocks. Among the cyclic gaps between marked blocks, at least one consists of two or more links. Delete this gap and retain the complementary path, with the marked blocks still in it. The forgetful map from $C_m$ to the retained attachment product is a base change of the omitted-factor product map, up to multiplication by the retained factors and inversion. It is smooth at the chosen weak seed, because that omitted word has at least two factors in $W^\circ$. Hence the component $Z$ dominates the irreducible retained path parameter space. The two-anchor joining lemma makes an exact retained path with all blocks of the fixed rational shape. An unspecified triple of the cyclic system remains unspecified on this path. Its determinant is therefore not identically zero on $Z$. The same applies to point coincidences. Internal exactness holds already in the fixed shape. This proves that every forbidden condition is proper on the \emph{same} component. The dense rational chart then meets their simultaneous complement in rational points. The small cases $m=2,3$ are the explicit seeds above.

Finally let the $m$ block shapes vary in $V_*\times\Spec D_3$ and apply the actual factor inverse to the last two projectivities. On its unit open this removes the cyclic closing equations without any equation on the block shapes, leaving $24m+6(m-2)+4=30m-8$ ordinary framed parameters. Every exactness condition is a further open. The rational points established with fixed shape meet this chart, so it is nonempty. Because the nilpotent ideal of $D_{3m}$ is nilpotent, the resulting open is the product with $D_{3m}$ of an open of the ordinary parameter space. Those ordinary parameters give an open in affine space by inverting the requisite torus coordinates. This proves Theorem~\ref{thm:upper}, with no claim about the entire cyclic stratum outside the chosen chart.

\section{Embedded nilpotence by sharing rows}\label{sec:embedded}
Take two copies of~\eqref{eq:block}, identify all nine $P/Q$ labels and count their six shared rows only once. The six private $O$ labels of each copy remain disjoint. There are 21 points and 28 rows; every shared point has two common and two private rows, and every private point has four rows. The full-matroid open is nonempty by the rational certificate in Section~\ref{sec:details-embedded}.

Use the common frame $P_0,P_1,P_2,P_3$ and write $P_4=(A,B,1),P_5=(C,D,1)$. Set $r=C-AD$, $s=B-A-D+AD$. The common row scheme is an open in these four boundary parameters: the $Q$ labels are the intersections of opposite sides. On an actual unit chart for each block, the boundary morphism is $(A,D,r,s)=(A,D,r,Lr)$ with block ring an open of $\QQ[A,D,L,b,t,r]/(r^2)$. Section~\ref{sec:details-embedded} gives the coordinate inverse. Gluing is the fibre product over the common boundary, so its ring is an open of
\[
\QQ[A,D,L_1,L_2,b_1,t_1,b_2,t_2,r]/(r^2,(L_1-L_2)r).
\]
The rational witness meets $L_1=L_2$. At that point set $\delta=L_1-L_2$ and restore the eight frame parameters to get the completion of Theorem~\ref{thm:embedded}. The ideal $(r^2,\delta r)=(r)\cap(r^2,\delta)$ has an embedded associated prime; the two-variable quotient has depth zero and dimension one, so the completed ring has depth 15 and dimension 16. Both blocks remain connected after two vertex deletions and share surviving boundary vertices, proving three-connectivity. This establishes the claimed second sharp threshold.

The shared-grid construction illustrates a different phenomenon from independent doubles. Away from the divisor $\delta=0$, the relation $\delta r=0$ eliminates $r$ entirely, leaving a reduced smooth scheme. At $\delta=0$, the same coordinate persists as a nilpotent supported on that divisor. Algebraically, multiplication by the nonzero class of $\delta$ annihilates $r$ although the reduced support has no singularity there. Thus the obstruction is invisible both in a generic reduced drawing and in the topology of the reduced support. The degree-four budget is used differently here: instead of adding extra connectors to the spare ports, the two blocks share the grid rows, allowing the two private incidence systems to constrain a common boundary. This gives a small saturated example with an embedded associated prime, rather than merely another product of independent double points.

\subsection{Boundary decoder and rational witness}\label{sec:details-embedded}
We give the actual boundary computation underlying Theorem~\ref{thm:embedded}. All four frame determinants of $P_0,P_1,P_2,P_3$ are units in the full-matroid block. In this new frame, $P_0=e_1,P_1=e_2,P_2=e_3,P_3=(1,1,1)$ and $P_4=(A,B,1),P_5=(C,D,1)$; we use a neighbourhood of the rational points below. The six $P$ coordinates determine the $Q$ labels as the intersections of opposite row lines, so the boundary scheme is a smooth open in $(A,B,C,D)$ or $(A,D,r,s)$, where $r=C-AD$, $s=B-A-D+AD$.

Use the original block parameters $b,t,u,v,x,e$ of Section~\ref{sec:block}, with $e^2=0$ and
\[
a=\frac{e-t((b-1)uv-1)x-1}{(b-1)tu}.
\]
The projective normalization of $P_4,P_5$ gives the following actual identities (on the unit chart):
\begin{equation}\label{eq:boundary}
\begin{gathered}
L=\frac{tx-b}{(b-1)tvx+(b-1)t-tx+b},\\
r=AD(A-1)e,\qquad s=Lr,\qquad
A_0=\frac{tx-1}{tuvx(b-1)},\quad D_0=\frac1{tx}.
\end{gathered}
\end{equation}
Here $A_0,D_0$ denote the values at $e=0$, and the reduced values of $C,B$ are $A_0D_0,A_0+D_0-A_0D_0$. We explain a direct check and inverse. Generate the six $P$ vectors by the projections of Section~\ref{sec:details-block}, abbreviating $[i,j,k]=\det(P_i,P_j,P_k)$. If $j=4,5$, its normalized first two coordinates are
\[
\frac{[j,1,2][0,1,3]}{[3,1,2][0,1,j]},\qquad
\frac{[0,j,2][0,1,3]}{[0,3,2][0,1,j]}.
\]
Substitute $a=a|_{e=0}+e/((b-1)tu)$, keep terms through degree one in $e$, and simplify. The reduced coordinates are as above, and the linear coefficients of $C-AD$ and $B-A-D+AD$ are respectively $A_0D_0(A_0-1)$ and $LA_0D_0(A_0-1)$. This verifies~\eqref{eq:boundary} by rational identities in $\QQ(b,t,u,v,x)[e]/(e^2)$; all denominators used are units on the stated chart. The explicit inverse below also supplies a direct verification over local rings, including other nilpotents in the smooth controls.

Given $A,D,L,b,t,r$ with $r^2=0$, define
\[
\begin{split}
e&=r/(AD(A-1)),\\
a_A&=-\frac{A\big[(Db-1)(A(D-1)+1)+DL(b-1)(1-A)\big]}
                {(D-1)(Db-1)},\\
a_D&=\frac{ADL[D(b-1)t+Db-1]}{Db-1},\\
A_0&=A-a_Ae,\quad D_0=D-a_De,\\
K&=D_0 L(b-1)t+(D_0 b-1)(L+1),\\
v&=-K/(L(b-1)),\quad u=L(D_0-1)/(A_0K),\quad x=1/(D_0t).
\end{split}
\]
Then recover $a$ as above and all labelled points by the block projections and change of frame. The reduced inverse follows by substitution into the formulas for $A_0,D_0,L$; the coefficients $a_A,a_D$ are obtained by differentiating the two displayed normalized coordinates with respect to $a$ and dividing by $(b-1)tu$, then applying the reduced inverse. Since $e^2=0$, subtraction of these corrections exactly recovers $A_0,D_0$. The formula $r=AD(A-1)e$ recovers $e$ and the identity $s=Lr$ recovers the remaining boundary coordinate. This proves both inverse compositions as rational identities in the square-zero ring. The displayed denominators are units at both rational witnesses below, so they define an actual nonempty open chart. In particular the block ring is an open of $\QQ[A,D,L,b,t,r]/(r^2)$ and its boundary map is exactly $(A,D,r,s)=(A,D,r,Lr)$.

To verify the shared-grid rational witness, set
\[
\begin{gathered}
A=9/125,\quad D=-29/25,\quad L_1=L_2=56/11,\quad r=0,\\
(b_1,t_1)=(3,2),\qquad (b_2,t_2)=(2,1).
\end{gathered}
\]
The inverse gives original controls $(a,b,t,u,v,x)$ equal to
\[
\begin{gathered}
(2,3,2,3,5,-25/58),\\
(1437/350,2,1,2800/479,1437/280,-25/29)
\end{gathered}
\]
for the two blocks. Normalize both to the common $P$ frame. The label order is the six reference labels, six cycle labels, three matching labels, then the six private reference labels of the second block. The following are integer representatives (signs need not be canonical):
\begin{center}
\begin{tabular}{r@{\quad}rrr|r@{\quad}rrr}
0&725&-1276&3125&11&261&3625&-3125\\
1&725&-957&3125&12&25&54&0\\
2&725&-957&2850&13&0&3364&-3125\\
3&1000&-682&3125&14&29&29&-25\\
4&6525&28391&-6250&15&40600&-32973&179625\\
5&406&-1276&3125&16&40600&-6496&179625\\
6&1&0&0&17&725&-116&2800\\
7&0&1&0&18&63425&16329&179625\\
8&0&0&1&19&91350&753217&-309125\\
9&1&1&1&20&14123&-32973&179625\\
10&225&-3139&3125&&&&
\end{tabular}
\end{center}
The two block tables share exactly the six grid rows. All point pairs are distinct and exactly the 28 listed triples vanish among the 1330 possible triples. In particular no unintended triple removes the chart at $L_1=L_2$. Equality of the nine common point variables imposes the boundary equalities, and the common six row equations are counted once. Thus the actual scheme is the stated fibre product; no extra equations are imposed beyond mixed exactness opens. The local algebra and connectivity arguments in Section~\ref{sec:embedded} prove Theorem~\ref{thm:embedded}.

\section{Reproducible finite certificates}\label{sec:certificates}
For clarity, the verification of the rational constructions consists only of exact finite arithmetic. No numerical rank inference, approximation or unproved genericity assumption enters the finite seeds. The following algorithm specifies the complete tests; each rational vector is represented by integers after multiplying through by a common denominator and dividing by the gcd. A nonzero vector is required for every point. For any ordered point list $p$ and prescribed row set $S$ (unordered triples), use:
\begin{quote}
\ttfamily
for each pair i < j: assert cross(p[i],p[j]) != 0\par
for each triple i < j < k:\par
\hspace*{1em} d = dot(cross(p[i],p[j]),p[k])\par
\hspace*{1em} assert (d == 0) == ((i,j,k) in S)
\end{quote}
This also excludes a four-point line because the listed linear triple system contains no two triples sharing a pair. The rank-three condition is certified by the displayed frame. To reconstruct the $45$-point $G_*$ point list apply the three block placements of Section~\ref{sec:details-regular} to the literal 15 points and normalize every vector. Its prescribed rows are three shifted copies of~\eqref{eq:block}, the six chain connectors and one final connector. Take the point order within each block to be $O_0,\ldots,O_5,P_0,\ldots,P_5,Q_0,Q_1,Q_2$; with zero-based labels, the last extra row is $(14,39,41)$. To reconstruct the $90$- and $135$-point seeds use the words of Section~\ref{sec:details-regular}, forming the projective partial products from the left, apply each to the fixed $G_*$ shape, and add the two listed cyclic connectors per link. In a zero-based indexing of the $45$-point shape the outgoing pairs are $(36,38),(37,40)$ and the two incoming anchors are $12,13$. The shared-grid list above uses~\eqref{eq:block} and its copy replacing each label $0\le i<6$ by $15+i$, leaving the others unchanged. Take the union of row sets.

The tests just specified give the following finite counts. The two- and three-word factors satisfy $L_i(hq_i)=0$, $L_i(hw)\ne0$ and $hq_i\ne w$ for $i=0,1$; all factor determinants, the basis determinant $\det[w,q_0,q_1]$, and the factor-chart denominators are nonzero. The product matrices are nonzero scalar matrices. These checks are separate from the all-length proof in Section~\ref{sec:details-regular}.
\begin{center}
\begin{tabular}{lrrrr}
\toprule
Construction&Points&All triples&Zero&Nonzero\\\midrule
Double block&15&455&17&438\\
Shared grid&21&1330&28&1302\\
Open block $G_*$&45&14190&58&14132\\
Two-word cycle&90&117480&120&117360\\
Three-word cycle&135&400995&180&400815\\\bottomrule
\end{tabular}
\end{center}
These finite certificates establish the stated exact rational witnesses and chart nonemptiness. The general nilpotence bound, the cycle criterion and the infinite-family proof are mathematical arguments, not conclusions drawn from finite testing.

\section{Discussion and open problems}
The results establish different boundaries for different aspects of incidence complexity. The upper-degree theorem concerns recognition and actual scheme universality in the named incidence model; the lower-degree and explicit degree-four constructions give structural information even in the full-matroid model. We summarize these statements without identifying distinct decision or deformation problems.
\begin{center}\small
\begin{tabular}{@{}lp{.75\textwidth}@{}}\toprule
Point degree & Established behaviour\\\midrule
At most two & Smooth exact schemes; the constructive chart gives rationality whenever nonempty.\\
At most three & Local complete intersections; connected schemes have square-zero nilradical in characteristic zero; geometric reducedness for cubic systems is in BPP.\\
Exactly four & Rational, three-connected full-matroid examples with arbitrarily high nilpotency index, and non-Cohen--Macaulay examples with embedded nilpotence.\\
At most / exactly five & $\exists\mathbb R$-complete named realization problem at exact degree five; whole-output smooth affine-open sparsification at maximum five, and universality on a good open at exact five.\\\bottomrule
\end{tabular}
\end{center}
In particular arbitrary actual-scheme singularity universality in characteristic zero cannot hold at maximum degree three, since lci is invariant under smooth equivalence and there exist non-lci finite-type singularities. Combined with the degree-five theorem, the least possible maximum degree permitting such universality belongs to $\{4,5\}$. The whole exact-four padding result makes maximum and exact four equivalent for this particular existence question without a connectivity restriction. The hardness threshold for the real feasibility problem is different: neither the lci theorem nor the reducedness algorithm is a polynomial-time real-realizability test. Whether simultaneous triple size and maximum degree three or four permit $\exists\mathbb R$-hardness remains unresolved here.

The square-zero theorem leaves the question whether a connected exact cubic planar scheme can be nonreduced at all in characteristic zero. The cycle criterion reduces it to legal generic parabolic return; a counterexample necessarily has a rational ordinary-double open. At degree four, the algebras $D_s$ have unbounded nilpotency index but are not the one-generator algebras $\QQ[t]/(t^{s+1})$ for $s>1$. Neither general degree-four scheme universality nor arbitrary prescribed one-generator nilpotence follows. Further questions include characteristic-two whole-scheme sparsification, whole-space smooth exact-five completion, and the algebraic complexity of fully sparse matroid realization schemes. We have allowed rich unnamed carriers in the universality construction, so the full-matroid restriction is not answered by it. The explicit exact-four examples have the stronger full-matroid property. These distinctions are essential to any attempt to close the degree thresholds.

\paragraph{Reproducibility.} All construction tables and coordinate formulas are given in the numbered sections, including the finite verification algorithms. The accompanying research-source distribution also includes the all-characteristic coefficient and cut certificates and the signed-arithmetic and query checks, as well as the coefficient, local-ring and structural verification programs for the compiler, exact cap-body data and checks, the exact-four padding checker, and the rational nilpotent-family and boundary-decoder programs. Computation certifies the stated fixed finite identities, examples and enumerations; the all-input forward/inverse, component and infinite-family statements use the uniform mathematical arguments in the text.

\section*{AI Statement}
\addcontentsline{toc}{section}{AI Statement}
OpenAI ChatGPT, using its advanced reasoning configurations, was extensively employed throughout the research underlying this paper. Its involvement went substantially beyond routine proofreading, programming assistance, or manuscript preparation.

The research proceeded through iterative cycles of mathematical exploration, conjecture formulation, proof development, counterexample searches, and critical review. For the computational and universality part, AI tools substantially contributed to the signed-clause gadgets, the hub and bridge forcing proofs, the cyclic carrier compiler and regularization, the all-boundary finite-avoidance and connectivity/forbidden-pattern arguments, the exhaustive scheme-level inverses and fibre descriptions, and the smooth-completion constructions and their finite certificates. AI substantially contributed to the all-characteristic replacement negative block and translation hub, the witnessed arithmetic selector and its query transfer, the polynomial-bit witness and ground-field degree arguments, and the marked peeling, separator and block-parameter algorithms. The AI substantially contributed to the derivation of the subcubic square-zero nilradical theorem, including the stress-propagation argument, the circulation-space characterization of infinitesimal motions, and the induced-cycle reduction. It also contributed to the formulation and proof of the geometric reducedness criterion and the polynomial-time reduction to polynomial identity testing.

On the constructive side, the AI substantially contributed to developing the explicit nonreduced incidence configurations, the scheme-theoretic coordinate descriptions, the rational exactly four-regular families with unbounded nilpotence, and the shared-grid construction exhibiting embedded nilpotence. It assisted in deriving the corresponding algebraic identities, inverse parametrizations, and exactness and connectivity arguments.

The AI was additionally used to develop and execute symbolic and exact-arithmetic verification programs, investigate potential counterexamples, perform repeated adversarial correctness audits, search and compare relevant mathematical literature, and identify limitations of the proposed results. It substantially assisted in organizing and drafting the manuscript and its detailed proofs.

The author directed the research programme, selected research objectives and mathematical questions, determined which conjectures and approaches to pursue, requested critical audits and stronger results, and made the decisions regarding the scope and presentation of the work.

AI-generated mathematical arguments and AI-assisted verification are not substitutes for independent human peer review. The paper provides explicit mathematical proofs and reproducible computational certificates to facilitate independent verification. Responsibility for the correctness, originality, attribution, and integrity of the work rests with the author.

\clearpage
\phantomsection

\end{document}